\documentclass[aps,prl,twocolumn,superscriptaddress,nofootinbib,floatfix,nobalancelastpage,longbibliography,preprintnumbers]{revtex4-2}

\usepackage{amsmath,amssymb,bm}
\usepackage{graphicx}
\usepackage{xcolor}
\usepackage[colorlinks=true,linkcolor=blue,citecolor=blue,urlcolor=blue]{hyperref}
\makeatletter
\long\def\@makefntext#1{\def\baselinestretch{1}\leftskip1em\parindent1em\noindent\nobreak\hskip-\leftskip\hb@xt@\leftskip{\hss\@makefnmark}#1\par}
\makeatother

\newcommand{\tr}{\operatorname{tr}}
\newcommand{\vev}[1]{\langle #1\rangle}
\newcommand{\dg}{^\dagger}
\newcommand{\cO}{\mathcal{O}}
\newcommand{\cF}{\mathcal{F}}
\newcommand{\Kmat}{K}
\newcommand{\psd}{\succeq 0}

\begin{document}

\title{Hadron masses from the lattice bootstrap}

\author{Andrea Guerrieri}
\affiliation{Department of Mathematics, City St.~George's, University of London, Northampton Square, EC1V 0HB, London, UK}
\author{Alessio Miscioscia}
\affiliation{C.~N.~Yang Institute for Theoretical Physics, Stony Brook University, Stony Brook, NY 11794, USA}
\author{Leonardo Rastelli}
\affiliation{C.~N.~Yang Institute for Theoretical Physics, Stony Brook University, Stony Brook, NY 11794, USA}
\affiliation{Simons Center for Geometry and Physics, Stony Brook University, Stony Brook, NY 11794, USA}

\date{\today}

\begin{abstract}
We show that the spectrum of a lattice gauge theory can be bounded from its
Hamiltonian Schwinger--Dyson equations. A hypothetical mass gap implies a positivity
condition on vacuum expectation values of commutators; excluding it gives rigorous
upper bounds on masses at fixed lattice spacing, in infinite volume, at finite $N$
or directly at $N=\infty$. The same method estimates decay constants and cubic hadron
couplings. In the 't~Hooft model the bounds on the four lowest mesons lie close to
the exact lattice levels and extrapolate to 't~Hooft's spectrum. We also bound the
two lightest bosons of adjoint QCD$_2$ at large $N$, and present first results for
large $N$ mesons and glueballs in $2+1$ dimensions.
\end{abstract}

\preprint{YIYP-SB-2026-23}

\maketitle

\textbf{\emph{Introduction.---}}%
Computing the hadron spectrum from the QCD Lagrangian is a defining problem of
strong-interaction physics. Monte Carlo simulation of Wilson's lattice
formulation~\cite{Wilson:1974sk} has turned it into a quantitative science. Its
results are statistical estimates, obtained in a finite volume from the decay
of Euclidean correlators, and their accuracy is limited by sampling noise,
which grows rapidly for excited states. The 't~Hooft large~$N$
limit~\cite{tHooft:1973alw}, in which the theory is expected to admit a string
description, is harder to reach: one either extrapolates from simulations at
several values of $N$~\cite{Lucini:2012gg,Bali:2013kia}, or uses volume
reduction~\cite{Eguchi:1982nm,GonzalezArroyo:1982hz,GonzalezArroyo:2015bya} to
trade the lattice for a single site when $N$ is sufficiently large. 
One would like instead to solve the lattice theory without sampling, with rigorous control of the errors, directly in infinite volume and, when desired, at $N=\infty$.

Such a strategy has emerged in recent years. Expectation values in a given
theory obey exact linear or quadratic relations -- the Schwinger--Dyson or loop
equations~\cite{Makeenko:1979pb} -- and exact positivity conditions; truncating
both to a finite set of operators gives a semidefinite program whose solution
bounds observables
rigorously~\cite{Anderson:2016rcw,Lin:2020mme,Han:2020bkb,Kazakov:2021lel}. For
lattice Yang--Mills theory this program was initiated by Anderson and
Kruczenski~\cite{Anderson:2016rcw} and developed further by Kazakov and
Zheng~\cite{Kazakov:2022xuh}, leading to two-sided bounds on the plaquette
average at $N=\infty$ and at finite
$N$~\cite{Kazakov:2022xuh,Kazakov:2024ool,Guo:2025fii}. These results concern
vacuum expectation values in the Euclidean formulation. The spectrum, which is
the primary output of lattice QCD, has so far remained out of reach of the Schwinger--Dyson
bootstrap.

\begin{figure*}[t]
    \centering \includegraphics[width=\textwidth]{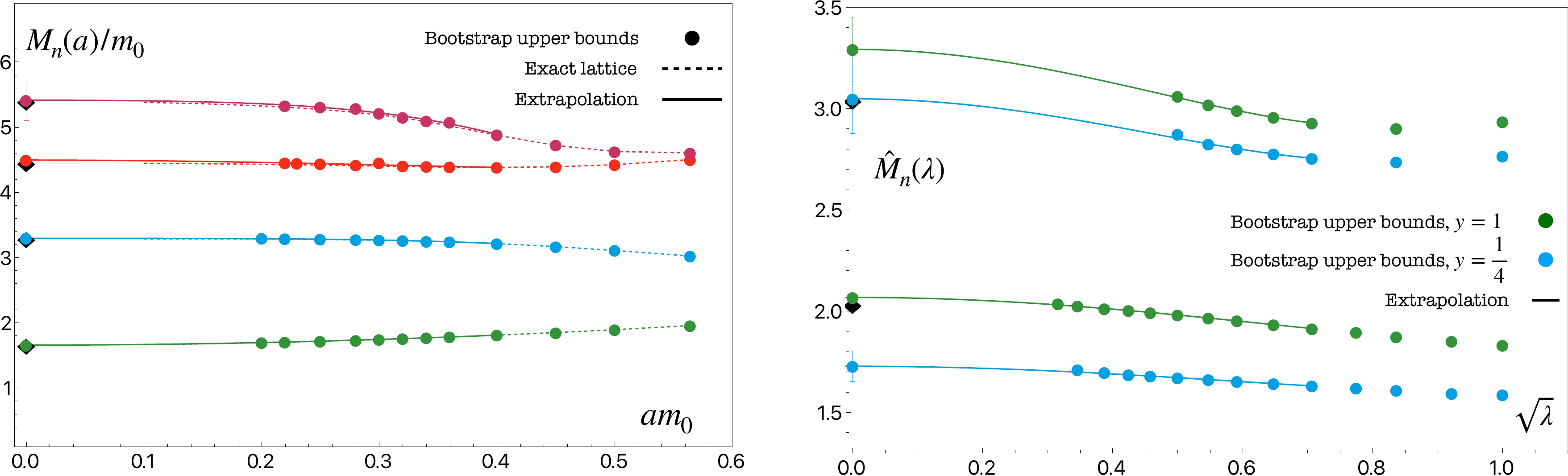}
    \caption{Upper bounds at $N=\infty$ (dots) and their continuum extrapolation (solid lines; the points at zero
lattice spacing carry the total error). \textit{Left:} One-flavor lattice 't~Hooft model at $m=m_0/2$: masses of the four
lightest mesons against the lattice spacing. Dashed lines: exact lattice levels. Diamonds: solutions of
't~Hooft's equation. \textit{Right:} Lattice adjoint QCD$_2$: masses $\hat M=M/(g\sqrt N)$ of the two lightest bosons
against $\sqrt\lambda=ag\sqrt N$, at the supersymmetric point $y=1$ and at $y=1/4$, with $y=2\pi m^2/(g^2N)$.
Diamonds: light-cone results at $y=1$~\cite{Bhanot:1993xp,Dempsey:2022uie}; the one for the second boson is
approximate. The bounds on the second boson assume an antiunitary symmetry of the vacuum.\footnote{Five points of the second boson ($\lambda=0.3, 0.35$ at both $y$, and $\lambda=0.42$ at $y=1/4$) are floating-point solver values without an exact certificate.}}
\label{fig:spectra}
\end{figure*}

\begin{figure}[t]
  \centering
  \includegraphics[width=0.9\columnwidth]{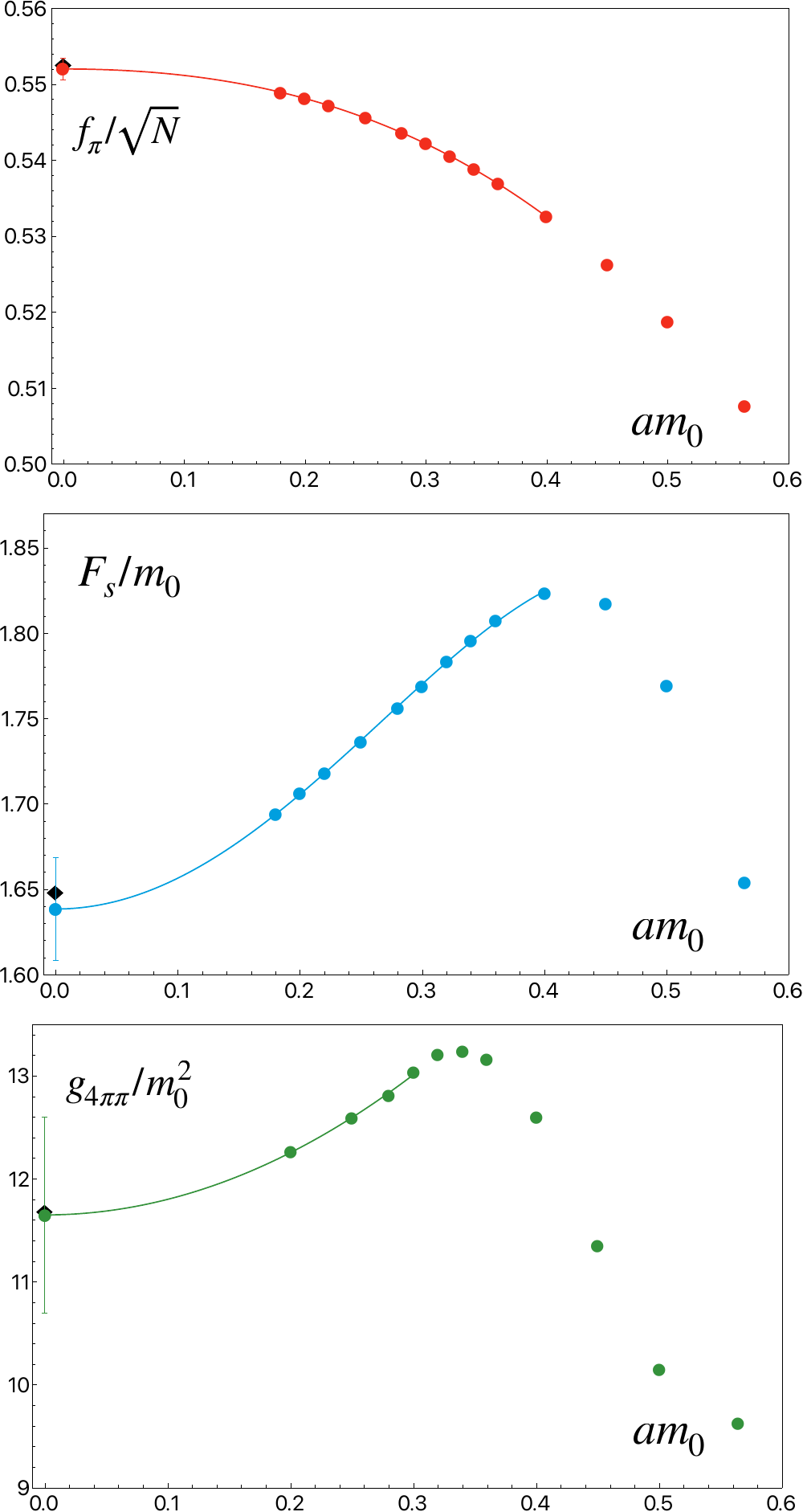}
  \caption{One-flavor lattice 't~Hooft model at $N=\infty$, $m_q=m_0/2$:
  bootstrap estimates of the pion decay constant $f_\pi/\sqrt{N}$
  and of the decay constant of the lightest scalar $F_{S,1}/m_0$ (labeled $F_s$ in the figure), defined in equations~\eqref{eq:fn},
  and of the coupling $g_{4\pi\pi}/m_0^2$ of the meson $n=4$ to two pions, defined in equation~\eqref{eq:vertex},
  against the lattice spacing. Curves: continuum fits; the points at zero lattice spacing carry the total error. Diamonds: values from 't~Hooft wave functions.}
  \label{fig:couplings}
\end{figure}

\begin{figure}[t]
\includegraphics[width=\columnwidth]{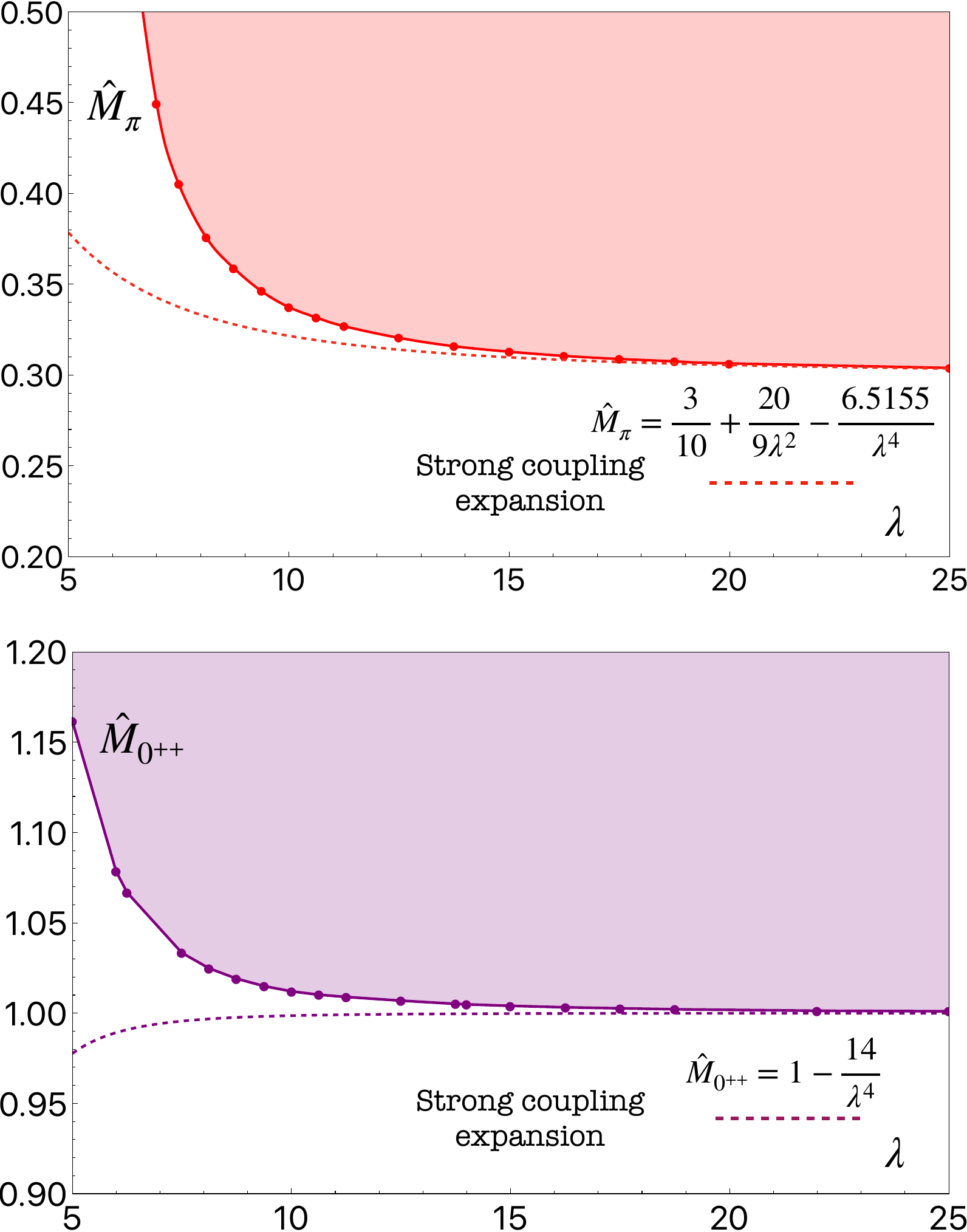}
\caption{Lattice gauge theory in $2+1$ dimensions at $N=\infty$: upper
bounds (dots) on the $0^{++}$ glueball, $\hat M = M_{0^{++}}/(g^2N)$ (bottom), and on the lightest meson, $\hat M = M_{\pi}/(g^2N)$
(top; staggered quarks with $m/(g^2N)=1/40$), against
$\lambda=a\,g^2N$. Dashed lines: strong-coupling expansion. The excluded region is colored.}
\label{fig:2p1}
\end{figure}

In this Letter we show how to bound the spectrum. Working with the Kogut--Susskind Hamiltonian~\cite{Kogut:1974ag}, we show that a gap $w$ above the vacuum in a given channel implies a single linear matrix inequality on vacuum data, Eq.~\eqref{eq:LMI} below. If no vacuum data satisfy it together with the constraints of the vacuum bootstrap, there must be a state below $w$. The outcome is a rigorous upper bound on the excitation
energy itself. Standard variational methods do not provide one in infinite
volume: they bound the energy of the vacuum and that of the excited state
separately, both from above, so that their difference, the only finite quantity,
is not bounded. Here the vacuum energy cancels identically, because only
commutators appear. The inequality descends from Feynman's sum-rule bound on
the excitation spectrum of superfluid
helium~\cite{Feynman:1954,FeynmanCohen:1956}; in the commutator form we use, it
is the positivity statement behind Rowe's equations-of-motion
method~\cite{Rowe:1968}. 
In our case the vacuum on which the sum rule is evaluated is not an input, but is itself constrained by the bootstrap.
The construction is general, but it is at $N=\infty$ that it is simplest and
reaches furthest into the spectrum, since infinite towers of hadrons are then stable. 
We benchmark the method on the exactly solvable 't~Hooft model~\cite{tHooft:1974pnl}, where we bound the four lightest mesons (Fig.~\ref{fig:spectra}, left) and estimate decay constants and cubic couplings (Fig.~\ref{fig:couplings}). We then bound the two lightest bosons of adjoint QCD$_2$, which is not exactly solvable (Fig.~\ref{fig:spectra}, right), and present first results for large $N$ mesons and glueballs in $2+1$ dimensions, where the gauge field is dynamical (Fig.~\ref{fig:2p1}). There the bounds are close to the strong-coupling expansion at large lattice coupling; approaching the continuum will require larger operator bases. The Supplemental Material contains an application at finite $N$, the $U(1)$ Schwinger model.

\textbf{\emph{Hamiltonian vacuum bootstrap.---}}%
We consider a local Hamiltonian $H$ on an infinite spatial lattice, with
continuous time. The examples we have in mind are gauge theories in the
Kogut--Susskind formulation~\cite{Kogut:1974ag}, with unitary link variables
$U_\ell$, their conjugate electric fields $E_\ell$ and matter fields on the
sites, whose physical states obey Gauss's law, but the construction is the same
for any local lattice Hamiltonian.

Let $\vev{\,\cdot\,}$ denote the expectation value in the exact vacuum
$|0\rangle$, and let $\{\mathcal O\}$ be the words built from the elementary fields, in a gauge
theory the gauge-invariant ones. There are infinitely many, and the conditions below relate
words of different lengths. 
In practice we keep the words up to a maximal length, and only the conditions that involve those words. Discarding conditions can only enlarge the allowed set, so the bounds are rigorous at any maximal length and improve monotonically as it is raised. The unknowns of the vacuum bootstrap
are the vacuum expectation values $\vev{\mathcal O }$ of the retained words, which we
call moments, subject to the following exact conditions:
\begin{list}{}{\setlength{\leftmargin}{2.3em}\setlength{\labelwidth}{1.9em}%
\setlength{\labelsep}{0.4em}\setlength{\itemsep}{0pt}\setlength{\parsep}{0pt}%
\setlength{\topsep}{3pt}\setlength{\partopsep}{0pt}}
\item[(i)] \emph{Stationarity}: $\vev{[H,\mathcal O ]}=0$, the Hamiltonian
Schwinger--Dyson equations.
\item[(ii)] \emph{Positivity}: $\vev{\cO_i\dg\cO_j}\psd$ for any set of
operators $\cO_i$ built from the retained words.
\item[(iii)] \emph{Ground-state positivity}:
$\vev{\cO_i\dg[H,\cO_j]}\psd$, nothing lies below the vacuum~\cite{Araujo:2023zjn,Fawzi:2023fpg}.
\item[(iv)] \emph{Gauss's law}: $\langle \mathcal O\, G_x\rangle=0$ for every word $\mathcal O$ such that $\mathcal O G_x$ is gauge invariant, where $G_x$ generates the gauge transformations at site $x$. This relates moments containing the divergence of the electric
field to moments with matter fields.
\item[(v)] \emph{Energy cap}: $\vev{h}\le e_{\rm var}$, where $h$ is the energy density and $e_{\rm var}$ the energy per site of any
explicit trial state~\cite{Wang:2023pym}. This discards every list of moments
with a larger energy per site, among them those of stationary states with an energy density above $e_{\rm var}$.
\end{list}

We call $\cF$ the convex set of moments satisfying (i)--(v). The true vacuum
lies in $\cF$, and minimizing the energy density over $\cF$ gives a rigorous lower bound
on the vacuum energy density, which together with (v) brackets it (the values for each model are given in Sec.~S6 of the Supplemental Material). This does not single out the vacuum: many points of $\cF$ remain, and the bounds below must hold for all of them.
We assume that the vacuum is invariant under the lattice translations and the other symmetries of $H$ that we impose, so that the moments can be taken symmetric.

\textbf{\emph{The spectral condition.---}}%
Choose a finite set of bosonic operators $\cO_i$ in a given symmetry channel and define the
two Hermitian matrices\footnote{Hermiticity of $\Kmat$ follows from Jacobi identity and stationarity.}
\begin{equation}\label{eq:pencil}
S_{ij}=\vev{[\cO_i\dg,\cO_j]},\qquad
\Kmat_{ij}=\vev{[\cO_i\dg,[H,\cO_j]]} .
\end{equation}
 For
$A=\sum_i x_i\cO_i$, inserting a complete set of energy eigenstates
$|n\rangle$ with $\omega_n=E_n-E_0$ gives
\begin{equation}\label{eq:sumrule}
x\dg(\Kmat-wS)\,x=\sum_{n\ge1}\Big[(\omega_n-w)\,|a_n|^2+(\omega_n+w)\,|b_n|^2\Big],
\end{equation}
with $a_n=\langle n|A|0\rangle$ and $b_n=\langle n|A\dg|0\rangle$; the vacuum
contributions cancel between the two terms of each commutator. The right-hand
side is manifestly non-negative if no state in the channel lies below $w$.
Hence
\begin{equation}\label{eq:LMI}
\omega_n\ge w\ \ \text{for all } n\ge1
\quad\Longrightarrow\quad \Kmat-wS\psd .
\end{equation}
This is our main tool. Both matrices are \emph{linear} in the moments, so
\eqref{eq:LMI} is a linear matrix inequality of the same kind as (ii) and
(iii). If no point of $\cF$ satisfies it, then
\begin{equation}\label{eq:bound}
\omega_1<w ,
\end{equation}
and the smallest such $w$, found by bisection, is a rigorous upper bound on the
lightest state in the channel. We do not need to determine the vacuum first. At fixed $w$ we ask whether any point of $\cF$ satisfies \eqref{eq:LMI}. In $1+1$ dimensions, for instance, we minimize the energy density over the moments satisfying (i)--(iv) and \eqref{eq:LMI} together: if the minimum lies above $e_{\rm var}$, there is none, and the bound follows.
This is the logic of any bootstrap problem in
its dual formulation: an assumption about the spectrum is excluded by showing
that it is inconsistent with exact constraints. Upper bounds on the gap of quantum spin systems were obtained in this spirit in
Refs.~\cite{Nancarrow:2022wdr,Xu:2026qjv}. 
More generally, if $\Kmat-wS$ has $k$
negative eigenvalues on the true vacuum, at least $k$ states lie below $w$ (at fixed momentum and discrete spectrum, as in large $N$ models). Beyond the lowest state in a
channel the exclusion is no longer a convex feasibility problem, but it can
still be certified: one fixes the operators that create the levels already
established and bounds their mixing with the remaining operators uniformly
over $\cF$ (see Sec.~S1 of the Supplemental Material). For the lowest level the assumption of a symmetric vacuum costs nothing: symmetrized moments still lie in $\cF$. Bounds on higher levels count negative directions, a property not preserved by averaging; for them we assume a unique vacuum invariant under the imposed symmetries.

On the true vacuum, $\Kmat-wS$ acquires a new negative direction each time $w$ crosses a positive solution of
\begin{equation}\label{eq:gevp}
\Kmat\,x=\omega\,S\,x \ .
\end{equation}
 Solved at the point of $\cF$ of lowest energy, \eqref{eq:gevp} gives estimates of the masses and of the operators that create the states. The bounds on excited states do not rely on these estimates: an eigenvector of \eqref{eq:gevp} only suggests which direction to fix, and any choice gives a valid bound.

Three remarks are in order. First, nothing in
\eqref{eq:pencil}--\eqref{eq:bound} assumes large $N$ or a gauge theory; the
anharmonic oscillator already illustrates it (see Sec.~S2 of the Supplemental Material).  Second, the commutator
form is what makes the condition usable in infinite volume. For operators of
lattice momentum $p$, $\cO_i(p)=\sum_r e^{ipr}\,T_r\cO_iT_r^{-1}$ with $T_r$ a
translation, the matrices per unit volume are
\begin{equation}
S_{ij}(p)=\sum_r e^{ipr}\,\vev{[\cO_i\dg,\,T_r\cO_jT_r^{-1}]} ,
\end{equation}
and similarly for $\Kmat$. Since commutators of local operators vanish at large
separation, these are \emph{finite} sums of local moments. For instance, if $\cO_i$ extends over three sites of a chain, only $|r|\le2$ contributes to $S$.
Third, Eq.~\eqref{eq:gevp} is the Hamiltonian counterpart of the
variational generalized eigenvalue problem of lattice
spectroscopy~\cite{Michael:1985ne,Luscher:1990ck}, with the Euclidean
correlator matrices $C(t)$ and $C(t_0)$ replaced by $\Kmat$ and $S$, and with no
statistical noise. The bounds can only improve as operators are added, and
they converge to the exact levels when the span of the $\cO_i$ contains an
operator creating the state from the vacuum, $A|0\rangle\propto|n\rangle$,
$A\dg|0\rangle=0$.\footnote{The argument assumes that the vacuum data converge, as expected once the conditions (i)--(v) are imposed. For spin systems with finite-range interactions a convergence theorem is proven in~\cite{Xu:2026qjv}.} 

\textbf{\emph{Large $N$.---}}%
In an $SU(N)$ gauge theory with coupling $g$, the 't~Hooft limit $N\to\infty$
with $\lambda=g^2N$ held fixed makes one more
exact condition available:
expectation values of products of gauge singlets \emph{factorize},
$\vev{AB}=\vev{A}\vev{B}$. Factorization closes the Schwinger--Dyson equations
on the moments of single-trace words and quark bilinears, at the price of
making them quadratic. Following~\cite{Kazakov:2021lel,Kazakov:2022xuh} we
relax it to a convex condition. The relaxation can only enlarge the allowed
set, which we continue to call $\cF$, so the bounds remain rigorous.

Three simplifications then occur: (a)~The commutator of two
quark bilinears dressed by Wilson lines is again a bilinear of the same
type, so $S$ and $\Kmat$ are linear in the variables of the relaxed vacuum bootstrap, namely the planar one-point data and the unknowns that replace their products, and no new
variables are introduced by the spectral problem. (b)~Mesons are
free and stable at $N=\infty$. There are no multi-particle thresholds in
\eqref{eq:sumrule}, every level is a sharp eigenvalue, and the whole tower is
accessible, rather than only the states below the first threshold.
When the quarks are in the fundamental representation they do not back-react on the glue, so the problem splits into a pure-gauge vacuum bootstrap followed by a spectral problem for the mesons. Adjoint fermions do back-react: there the vacuum bootstrap contains glue and fermions together.
(c)~There is no extrapolation in $N$ and none in the volume. This is to be
contrasted with reduced
models~\cite{Eguchi:1982nm,GonzalezArroyo:1982hz,GonzalezArroyo:2015bya},
which reach large $N$ by Monte Carlo simulation at large but finite $N$: here
$N$ and the volume are both infinite, and the only approximation is the
truncation in operator length. 

These facts have a simple interpretation. The $N=\infty$ theory is a classical
Hamiltonian system, with the gauge-invariant expectation values as coordinates
on its phase space~\cite{Yaffe:1981vf}. In this language (i) states that the
vacuum is a critical point of the classical Hamiltonian, (iii) that it is a
local minimum, $S$ is the symplectic form and $\Kmat$ the Hessian restricted to
the directions generated by the $\cO_i$, and \eqref{eq:gevp} is the
small-oscillation problem whose frequencies are the meson masses. Yaffe's
coherent-state variational algorithm, recently
revived~\cite{Yaffe:2026rcs}, explores this phase space from the inside, by
parametrizing a family of states; it yields upper bounds on the vacuum energy
and estimates of the spectrum. The bootstrap approaches the same minimum from
the outside, through a convex relaxation, and this is what allows it to
certify bounds on the masses. The two are naturally complementary: a
variational energy is exactly the input required by the cap (v). 

\textbf{\emph{Benchmark: the 't~Hooft model.---}}%
Our benchmark is $SU(N)$ gauge theory in one spatial dimension, with link variables $U_n$, electric fields $E_n$ obeying
$[(E_n)_{ij},(U_n)_{kl}]=\delta_{jk}(U_n)_{il}$ -- so that $E_n$ rotates $U_n$
from the left and transforms in the adjoint at the left end of the link --
and one $N$-component staggered fermion $c_n$ per site.\footnote{In the planar $U(N)$ normalization; for $SU(N)$ one subtracts $\delta_{ij}(U_n)_{kl}/N$, which does not contribute at $N=\infty$.} In lattice units,
\begin{equation}\label{eq:H2d}
\begin{aligned}
H={}&-t\sum_n\big(c_n\dg U_nc_{n+1}+\text{h.c.}\big)
+m\sum_n(-1)^n c_n\dg c_n\\
&+\frac{g^2}{4}\sum_n\tr E_n^2 ,
\end{aligned}
\end{equation}
with $t=\tfrac12$ for unit speed of light. A single staggered fermion describes
one Dirac flavor, and one unit of fundamental flux costs $\lambda/4$ per link,
so the string tension is $\sigma=\lambda/4$. The continuum limit is
$\lambda\to0$ at fixed $m^2/\lambda$ (in lattice units), where the meson
masses $M_n$ are the eigenvalues of 't~Hooft's
equation~\cite{tHooft:1974pnl}
\begin{equation}\label{eq:tHooft}
M^2\phi(x)=\Big(m^2-\frac{\lambda}{2\pi}\Big)\frac{\phi(x)}{x(1-x)}
-\frac{\lambda}{2\pi}\,\mathrm{P}\!\!\int_0^1\!dy\,\frac{\phi(y)}{(x-y)^2},
\end{equation}
with alternating parity and $M_n^2\simeq2\pi\sigma n$ at large
$n$. We quote masses in units of $m_0\equiv\sqrt{\lambda/(2\pi)}$, so that the
lattice spacing is $am_0$; the quark mass $m$ is denoted $m_q$ in the figures.

The vacuum variables are the gauge-invariant string density matrix
$\rho_{kl}=\tfrac1N\vev{c_l\dg\,U_l\cdots U_{k-1}\,c_k}$ and the moments with
electric-field insertions that stationarity couples to it. For the spectral
problem we use the string bilinears
\begin{equation}
\cO_{\ell}(n)=\tfrac{1}{\sqrt N}\,c_n\dg\,U_n\cdots U_{n+\ell-1}\,c_{n+\ell}
\end{equation}
and their conjugates, with $|\ell|\le L_0$, projected on momentum $p$ (with
respect to translations by two sites) and on parity. We keep string bilinears up to length $L_0=8$--$28$ links
and, in the
positivity conditions, electric-flux operators on up to $\Lambda_E=8$--$12$
links on either side of a site. Like the cutoff in length, $\Lambda_E$ only
discards conditions, so the bounds remain rigorous. An example on three sites, worked out by hand, is in Sec.~S3 of the Supplemental Material. The largest problems have
 $4.7\times10^4$ moments and $4.1\times10^4$ linear conditions.\footnote{The largest problem takes 14~h and 122~GB on one
node.}
For the cap (v) we use a color-singlet Slater determinant that closely approximates the $N=\infty$ Hartree--Fock vacuum. It is built from fractions, so that its energy is computed exactly, without rounding errors (see Sec.~S6 of the Supplemental Material).\footnote{In this model the Hartree--Fock approximation is exact at $N=\infty$ in axial gauge, so the energy of our trial state, computed exactly, is within $10^{-9}$ of the vacuum energy per site. The benchmark is therefore designed to test the spectral condition: the cap fixes one number, the energy, and the bootstrap has to determine from it all the other moments that enter $S$ and $K$. A cap this tight is not essential. At $am_0=0.28$ a cap $2.3\times10^{-5}$ above the vacuum energy gives bounds $0.53\%$ (lightest meson) and $0.98\%$ (second meson) above the exact levels at $L_0=16$; with the exact cap they are $0.08\%$ and $0.16\%$ at $L_0=18$. The two comparisons differ both in the cap and in the window ($L_0=16$ vs 18), so they bound the effect of the cap rather than isolate it.} 

\begin{figure}[t]
  \centering
  \includegraphics[width=0.9\columnwidth]{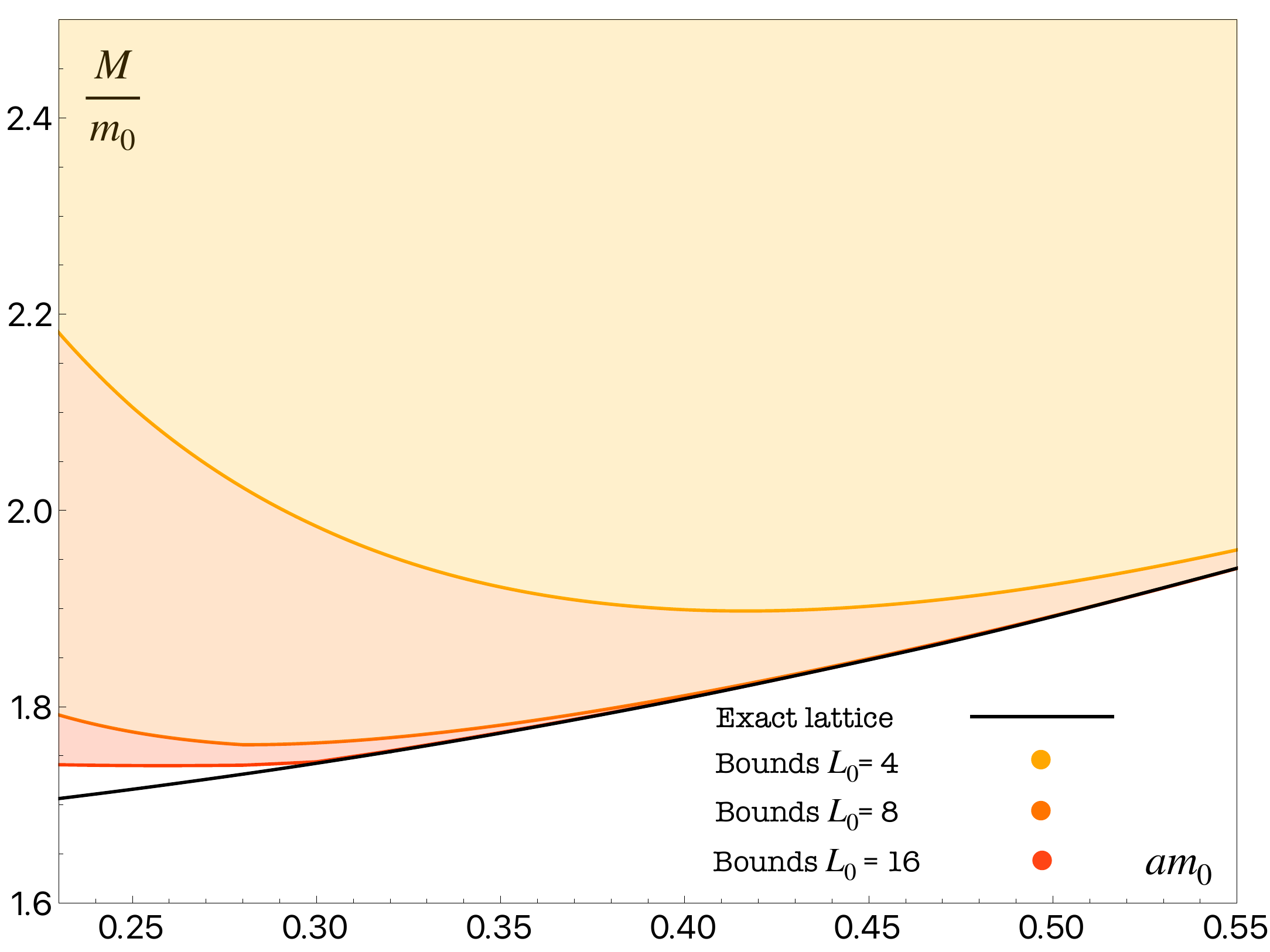}
  \caption{Upper bounds on the mass of the lightest meson in the 't~Hooft model against the lattice spacing, for several window lengths $L_0$. The bounds decrease towards the exact lattice value as $L_0$ grows. They are certified at a discrete set of lattice spacings; the curves join these points.}
  \label{fig:bounds}
\end{figure}

Figure~\ref{fig:bounds} shows the bound on the lightest meson, which we call the pion, for several window lengths $L_0$. At $am_0=0.4$ the largest window shown, $L_0=16$, already bounds its mass to within 0.02\%.  Towards the continuum the meson extends over more and more links, and both $L_0$ and $\Lambda_E$ must grow: for the bounds that we extrapolate we never use $L_0\,am_0<4.4$, about $5.5$ confinement lengths $1/\sqrt\sigma$.

To reach the continuum we fit the bounds at $am_0\le0.4$, at fixed quark mass, with $M_n/m_0=c_0+c_2(am_0)^2+c_4(am_0)^4$. The extrapolated masses $c_0$ are estimates, no longer bounds. Their error includes the uncertainty of the fit and the dependence on the fit function and on the range of $am_0$ (see Sec.~S7 of the Supplemental Material; for $n=3,4$ the fit is unweighted).

Table~\ref{tab:spectrum} and Fig.~\ref{fig:spectra}, left compare them with the solutions of 't~Hooft's equation. The four masses agree within $1.1\%$, and within the error of the extrapolation. The squared masses also show the linear Regge trajectory of the model: a straight-line fit of $M_n^2$ against $n$ gives a slope of $8.9(1.0)$ in units of $\lambda/(2\pi)$, against $8.8$ from 't~Hooft's equation for the same four mesons. The asymptotic value, $\pi^2\simeq9.87$, is reached only at large $n$.
The lightest mesons of this model were also studied by Monte Carlo simulation of the twisted Eguchi--Kawai model~\cite{GarciaPerez:2016wkv}.

\begin{table}[b]
\caption{Meson masses in units of $m_0=\sqrt{\lambda/(2\pi)}$ at $m=m_0/2$:
bootstrap extrapolated to the continuum, exact lattice value extrapolated to the continuum (obtained from the $N=\infty$ lattice bound-state equation on the Hartree--Fock vacuum and extrapolated with the same fit), and solution of 't~Hooft's equation~\eqref{eq:tHooft}.}
\label{tab:spectrum}
\begin{ruledtabular}
\begin{tabular}{cccc}
$n$ & bootstrap & exact lattice & 't~Hooft \\
\hline
1 & 1.656(10) & 1.654(5) & 1.6485 \\
2 &  3.29(8)  & 3.285(13)  & 3.2845 \\
3 & 4.49(6)   & 4.46(2)  & 4.4473 \\
4 & 5.41(31)  & 5.39(13) & 5.3938 \\
\end{tabular}
\end{ruledtabular}
\end{table}

\textbf{\emph{Decay constants and three-meson couplings.---}}%
The eigenvectors of \eqref{eq:gevp} carry more information than the masses.
Let $(\omega_n,x_n)$ be a solution in a given channel, normalized to
$x_n\dg Sx_n=1$, and let $A_n=\sum_j(x_n)_j\cO_j$. Since $x\dg Sx=\|A|0\rangle\|^2-\|A\dg|0\rangle\|^2$ for $A=\sum_jx_j\cO_j$,
at $N=\infty$ and for a complete set of
operators $A_n$ creates the meson $|n\rangle$ from the vacuum with unit norm,
while $A_n\dg|0\rangle=0$. Matrix elements then follow from commutators. For a
local operator in the span of the $\cO_j$, $X=\sum_ju_j\cO_j$,
\begin{equation}\label{eq:decay}
\langle n|X|0\rangle=\vev{[A_n\dg,X]}=x_n\dg S\,u .
\end{equation}
Taking for $X$ the vector current $J$ (odd parity) or the scalar density
$\bar\psi\psi$ (even parity) gives the decay constants
\begin{equation}\label{eq:fn}
f_n=\frac{|x_n\dg S\,u_J|}{\sqrt{\omega_n}},\qquad
F_{S,n}=|x_n\dg S\,u_S|\,\sqrt{\omega_n}
\end{equation}
in lattice units.

The amplitude for a meson $c$ to decay into two mesons $a$ and $b$ is of order
$1/\sqrt N$, and it is obtained from the same eigenvectors. The operator
$[H,A_c]-\omega_cA_c$ no longer creates the meson $c$; what is left at leading
order is its amplitude to create the pair, which two further commutators
extract:
\begin{equation}\label{eq:vertex}
C_{abc}=\sqrt N\,\vev{\big[\big[\,[H,A_c]-\omega_cA_c\,,A_b\dg\big],A_a\dg\big]} ,
\end{equation}
with $A_c$ at rest and $A_a$, $A_b$ at momenta $\pm p/(2a)$, where $p$ is the
momentum per two-site cell. The subtraction matters because $A_c$ also has an amplitude of order $1/\sqrt{N}$ to create the pair $ab$ directly; its contribution to Eq.~\eqref{eq:vertex} is proportional to $\omega_a+\omega_b-\omega_c$ and vanishes when energy is conserved.
Equation~\eqref{eq:vertex} equals the vertex when energy is
conserved, $\omega_c=\omega_a(p)+\omega_b(p)$, a condition that fixes $p$ in
terms of the masses and dispersion relations given by the bootstrap itself.
The physical coupling is $g_{abc}=4\sqrt{\omega_c\omega_a\omega_b}\,|C_{abc}|$ in lattice units.

The status of these quantities differs from that of the masses. For fixed
operators the expectation values in \eqref{eq:decay} and \eqref{eq:vertex} are linear in the moments, so their range over $\cF$ can be
certified. The decay constants and couplings themselves are
estimates and not bounds, because the eigenvectors $x_n$ are not linear in the
moments. We evaluate them at the point of $\cF$ of lowest energy.
Table~\ref{tab:couplings} and Fig.~\ref{fig:couplings} show the results in
the 't~Hooft model for the pion decay constant, the decay constant of the
lightest scalar, and the three-meson coupling $g_{4\pi\pi}$ of the second
parity-even meson ($n=4$ in Table~\ref{tab:spectrum}) to two pions, compared with the
overlap integrals of 't~Hooft wave
functions~\cite{Callan:1975ps,Einhorn:1976uz}.
\begin{table}[t]
  \caption{Decay constants and a three-meson coupling at $m=m_0/2$, normalized as $f/\sqrt N$ and $\sqrt N g$, with $F_{S,1}$ in units of $m_0$ and $g_{4\pi\pi}$ in units of $m_0^2$. Columns: bootstrap and exact lattice values extrapolated to the continuum (the fits are described in Sec.~S7 of the Supplemental Material), and values from 't~Hooft wave functions.\footnote{The near-equality $F_{S,1}\simeq M_1\simeq g_{4\pi\pi}/(4\sqrt{\pi}m_0)$ at $m=m_0/2$ is not an identity in the quark mass: at $m^2/m_0^2=0.24$ and $0.26$, $F_{S,1}/m_0=1.6470,\,1.6496$ while $M_1/m_0=1.6262,\,1.6702$.}}
  \label{tab:couplings}
  \begin{ruledtabular}
  \begin{tabular}{lccc}
    & bootstrap & exact lattice & 't Hooft \\
    \hline
    $f_\pi$               & 0.5520(14) & 0.5525(11) & 0.5526 \\
    $F_{S,1}$             & 1.638(30)  & 1.6492(26) & 1.6485 \\
    $g_{4\pi\pi}$         & 11.65(95)  & 11.715(19) & 11.688 \\
  \end{tabular}
  \end{ruledtabular}
\end{table}

\textbf{\emph{Adjoint QCD$_2$.---}}%
The same method applies to $(1+1)$-dimensional
QCD with one Majorana fermion in the adjoint representation. This theory is not exactly solvable.
We use the lattice Hamiltonian in the convention of~\cite{Dempsey:2023fvm}. Each site $n$ carries a
traceless Hermitian matrix of Majorana fermions $X_n=\sqrt2\,\chi_n^A T^A$,
and each link a unitary $U_n$ with its electric field $E_n$ (the left generator). In
lattice units,
\begin{equation}\label{eq:Hadj}
\begin{aligned}
aH={}&\frac{\lambda}{4N}\sum_n\tr E_n^2\\
&-\frac{i}{2}\sum_n\big(1+(-1)^n am\big)\,\tr\big(X_n U_n X_{n+1}U_n\dg\big) ,
\end{aligned}
\end{equation}
with $ \lambda=(a\,g\sqrt N)^2$. A Majorana
fermion has no on-site mass term: the mass $m$ enters as a staggered modulation of the
hopping. It is measured by the dimensionless ratio $y=2\pi m^2/(g^2N)=2\pi(am)^2/\lambda$,
and at $y=1$ the continuum theory is
supersymmetric~\cite{Kutasov:1993gq,Boorstein:1993nd}.

At $N=\infty$ the vacuum bootstrap is built as in the 't~Hooft model, with
single-trace words in $X$, $U$ and $E$ in place of the string bilinears, and
the spectral condition \eqref{eq:LMI} is applied to bosonic single-trace
operators (up to 37 operators for the lightest boson and 33 for the second; see Sec.~S4 of the Supplemental Material). 
For the cap (v) we cut the chain into blocks of up to 2048 sites with no flux between them, and take in each block the Gaussian fermion state of lowest energy. Unlike in the 't~Hooft model, this state is not exact at $N=\infty$.
Fig.~\ref{fig:spectra}, right shows the upper bounds on the two
lightest bosons at the supersymmetric point $y=1$ and at $y=1/4$, for
$\lambda\le1$. The bounds on the second boson assume an antiunitary symmetry
of the vacuum, complex conjugation combined with $X_n\to(-1)^nX_n$, which
holds if the vacuum is unique. For the lightest boson the bounds extend down to $\lambda=0.10$ at $y=1$ and $\lambda=0.12$ at $y=1/4$, and for the second boson down to $\lambda=0.25$. The extrapolations use $\lambda\le0.5$, with terms $a^2$ and $a^4$ in the lattice spacing $a=\sqrt\lambda$ (see Sec.~S7 of the Supplemental Material).

Table~\ref{tab:adj} compares the results with light-cone quantization,\footnote{Light-cone results are quoted as $M^2=z\,g^2N/(2\pi)$ in our normalization, i.e. $\hat M=\sqrt{z/2\pi}$ (e.g. $z=25.9\to2.030$).} at $N=\infty$ where available~\cite{Bhanot:1993xp,Boorstein:1993nd,Gross:1997mx,Dempsey:2022uie} and at $N=2$ for the lightest boson at $y=1/4$~\cite{Dempsey:2022uie}. The extrapolated masses lie above the light-cone values (at $y=1/4$ the comparison is with $N=2$). The excess is of the size expected from the extrapolation itself: the same fit function applied to the exact $SU(2)$ levels of this Hamiltonian on a ring of 12 sites, for $\lambda=0.25$ to $0.5$, gives 1.69 at $y=1/4$ and 2.05 at $y=1$, against the $SU(2)$ light-cone values 1.59 and 2.02.

\begin{table}[t]
\caption{Boson masses of adjoint QCD$_2$ at $N=\infty$ in units of $g\sqrt N$: bound at the smallest lattice coupling $\lambda$ reached, continuum extrapolation, and light-cone results. The bounds on the second boson assume an antiunitary symmetry of the vacuum.}
\label{tab:adj}
\begin{ruledtabular}
\begin{tabular}{cccccc}
$y$ & level & $\lambda$ & bound & extrapolated & light cone \\ \hline
$1$   & 1 & 0.10 & 2.037 & 2.07(3)      & 2.03~\cite{Bhanot:1993xp} \\
$1$   & 2 & 0.25 & 3.059 & 3.3(2) & $\approx3.04$~\cite{Dempsey:2022uie} \\
$1/4$ & 1 & 0.12 & 1.711 &  1.73(8)     & 1.59$^{a}$ \\
$1/4$ & 2 & 0.25 & 2.874 & 3.0(2) & --- \\
\end{tabular}
\end{ruledtabular}
\begin{flushleft}\footnotesize
$^{a}$ $SU(2)$, Ref.~\cite{Dempsey:2022uie}.\\
\end{flushleft}
\end{table}

\textbf{\emph{Beyond two dimensions.---}}%
The 't~Hooft model tests the spectral condition and the quark sector, and
adjoint QCD$_2$ shows that the method does not rely on solvability; in both
models the gauge field has no local dynamics. In $d\ge2$ spatial dimensions
the Kogut--Susskind Hamiltonian acquires a magnetic term,
\begin{equation}\label{eq:HKS}
\begin{aligned}
H={}&\frac{g^2}{4}\sum_{\ell}\tr E_\ell^2
-\frac{1}{g^2}\sum_{p}\big(\tr U_p+\tr U_p\dg\big)\\
&-t\sum_{x,\mu}\eta_\mu(x)\big(c_x\dg U_{x,\mu}c_{x+\hat\mu}+\text{h.c.}\big)
+m\sum_x\epsilon(x)\,c_x\dg c_x ,
\end{aligned}
\end{equation}
where $U_p$ is the product of links around a plaquette and $\eta_\mu$,
$\epsilon$ are the staggered signs, and $t=1/2$ as in $1+1$ dimensions. The
magnetic term
makes the pure-gauge vacuum nontrivial, and the vacuum bootstrap involves
Wilson loops with electric insertions, as in the Lagrangian
studies~\cite{Anderson:2016rcw,Kazakov:2022xuh}. The spectral condition is
unchanged, with mesons created by open strings ending on quarks and glueballs
by closed loops. For a closed loop $\cO$ the commutator $[\cO\dg,\cO]$ vanishes, so we use $\cO$ together with $i[H,\cO]$.

In $2+1$ dimensions we have so far applied the method on the infinite square
lattice at $N=\infty$, with one flavor of staggered quarks, at finite lattice
coupling $\lambda=a\,g^2N$ in the range 5--25 for the glueball and 7--25 for the meson. We bound the lightest meson, created by a quark and an
antiquark joined by strings of up to three links, at quark mass $m/(g^2N)=1/40$, and the
$0^{++}$ glueball. Masses are given in units of $g^2N$,
which in $2+1$ dimensions has dimensions of mass. For the cap (v) we use the strong-coupling state in
which each quark can hop to a neighboring site, with the hopping amplitude as a
variational parameter; it is tight at large $\lambda$ and looser towards the
continuum. 
For the glue, whose vacuum is independent of the quarks at $N=\infty$, the cap is the energy of the best product of single-plaquette states in axial gauge. Fig.~\ref{fig:2p1} compares the bounds with the strong-coupling
expansion, an estimate rather than a bound, which is reliable at the larger
couplings.  The bounds lie above it by 0.1\% at $\lambda=25$, and by 1.3\% for the glueball and 5\% for the meson at $\lambda=10$. Below $\lambda\simeq 10$ the strong-coupling expansion itself becomes unreliable, and the bounds move away from it because the operator basis is small and, for the meson, the energy cap is loose. Enlarging both is the next step towards the continuum.

\textbf{\emph{Discussion.---}}%
We have shown that hadron masses in a lattice gauge theory can be bounded
from above by semidefinite programming, using only the Hamiltonian equations of
motion, positivity, and one linear matrix inequality per channel. The bounds
are rigorous for the lattice theory at fixed spacing, in infinite volume and,
in the 't~Hooft limit, at $N=\infty$; they improve monotonically with the
operator set; and they come with the operators that create the states. To our
knowledge these are the first rigorous upper bounds on the hadron masses of a
lattice gauge theory.\footnote{Other recent proposals concern spin systems~\cite{Nancarrow:2022wdr,Xu:2026qjv} or the
adjoint sector of matrix quantum mechanics~\cite{Lin:2025srf,Cho:2025vws}. For single-trace
operators the connected correlators that enter such bounds are suppressed at large $N$ and are not
determined by the planar vacuum data.} Two limitations should be kept in mind. First, the
continuum limit remains an extrapolation, and the operator set must grow with
the correlation length. Second, the bounds on masses are one-sided; lower bounds at
$N=\infty$ require different ideas. 

Several extensions are within reach. At finite $N$ the
conditions (i)--(v)
and \eqref{eq:LMI} apply as they stand, with no factorization, and the problem
is convex at the price of multi-trace variables~\cite{Kazakov:2024ool}; the
bounds then apply to the stable states below threshold in each channel. We show the example of the $U(1)$ Schwinger model in Sec.~S5 of the Supplemental Material, where the bounds hold under the assumption that the electric flux entering the window obeys $|L|\le 3$, and the continuum extrapolation matches the literature value for the first meson. The
masses, decay constants and three-meson couplings obtained in this way are the
natural input for the bootstrap of large $N$ meson
scattering~\cite{Albert:2022oes}, and can be compared with its bounds. Because the method deals only
with ground-state expectation values, a $\theta$ angle or a chemical potential
poses no problem of principle. Finally, $S$ and $\Kmat$ are the first two moments
of the spectral function of the operators $\cO_i$; nested commutators give
higher moments, and with them access to dynamical information beyond the
masses. The case of most interest is of course $3+1$ dimensions, to which we
hope to return.

\begin{acknowledgments}
The work of LR is supported in part by NSF grant
PHY-2513893 and by the Simons Foundation grant 681267 (Simons Investigator
Award). AG is supported by a Royal Society University Research Fellowship, URF/R1/241371. We used Claude Opus 5.5 and Claude Fable 5 (Anthropic) to write code and to assist with writing the manuscript.
\end{acknowledgments}

\bibliography{references}

\end{document}


\newcommand{\op}[1]{\mathcal{#1}}
\newcommand{\de}{\mathrm d}
\newcommand{\Tr}{\operatorname{Tr}}
\newcommand{\ket}[1]{\left |#1 \right \rangle }

\title{Supplemental Material}
\maketitle
\section{Excited levels}\label{sec:excited}
The main text gives an upper bound on the lightest state of a channel. Here we derive it, and we explain how to bound the states above it. For these the condition is no longer convex in the unknowns of the bootstrap, and we show how to reduce it to semidefinite programs.
Let $\mathcal O_1,\dots,\mathcal O_m$ be the operators of one channel, $\mathcal O_x=\sum_i x_i\mathcal O_i$,
and at the vacuum let \[S_{ij}=\langle[\mathcal O_i^\dagger,\mathcal O_j]\rangle , \hspace{1 cm} K_{ij}=\langle[\mathcal O_i^\dagger,[H,\mathcal O_j]]\rangle \ ,\]
and $M=K-wS$ with $w>0$. Inserting a complete set of
eigenstates, with $\omega_n=E_n-E_0$,
\begin{equation}
  x^\dagger M x=\sum_n(\omega_n-w)|\langle n|\mathcal O_x|0\rangle|^2+\sum_n(\omega_n+w)|\langle n|\mathcal O_x^\dagger|0\rangle|^2 \ .
  \label{eq:spec}
\end{equation}
Suppose $x^\dagger Mx<0$ on a $k$-dimensional subspace $\mathcal X$. The map $x\mapsto P\,\mathcal O_x|0\rangle$, with $P$ the projector orthogonal to the vacuum, has no kernel in $\mathcal X$: if all the form factors $\langle n|\mathcal O_x|0\rangle$ with $n\ge1$ vanished,
\eqref{eq:spec} would give $x^\dagger Mx\ge0$. Its image is therefore a $k$-dimensional space of states orthogonal to
the vacuum on which $\langle\psi|(H-E_0-w)|\psi\rangle\le x^\dagger Mx<0$, and by the min-max principle\footnote{Min-max principle: if $\langle\psi|H|\psi\rangle<w\langle\psi|\psi\rangle$
for every nonzero $\psi$ in a $k$-dimensional space, then $ H$ has at least $k$
eigenvalues below $w$ (counted with multiplicity). Otherwise some nonzero $\psi$ in that space
would be orthogonal to all of them, and so would have $\langle\psi|H|\psi\rangle\ge w\langle\psi|\psi\rangle$.} the spectral subspace of $H-E_0$ below $w$ in the channel has dimension at least $k$. When the spectrum there is discrete, as for the stable mesons at fixed momentum at $N=\infty$, these are $k$ levels. We assume a unique vacuum, which is the one removed by $P$. For $k=1$ this is precisely the condition used in the main text, but we shall explain how to impose it for higher levels. We start with the second level.

\emph{The problem.} The matrix $M$ depends on the vacuum through the moments $y$, and each of its entries is a linear function of $y$ plus a constant. We do not know the moments of the true vacuum, only that they lie in the set $\mathcal F$ defined by the conditions (i)--(v) of the main text. Since $\mathcal F$ contains only symmetric moments, this argument requires the vacuum to be unique and invariant under the imposed symmetries (see the main text); averaging over symmetry-related vacua does not preserve the number of negative directions. To prove $\omega_2<w$ we must therefore show that $M(y)$ has at least two negative eigenvalues for every $y$ in $\mathcal F$. For one negative eigenvalue the hypothesis to exclude is $M(y)\succeq0$, which is convex. For two it is that $M(y)$ has at most one negative eigenvalue, which is not.

\emph{The idea.} We fix a first direction $v$, the same for all $y$, and show that it is negative. We then look for a second negative direction among the remaining ones, and this one may depend on $y$. For $v$ we take the lowest eigenvector of $Kx=\omega Sx$ at a reference point $y_0$, found numerically. This choice needs no justification: a bad $v$ gives a weak bound, never a wrong one. The columns of $W$ span the rest of the channel and are chosen such that $W^\dagger M(y_0)v=0$. In this basis
\begin{equation}
  M=\begin{pmatrix}-a & q^\dagger\\ q & M_{WW}\end{pmatrix},\qquad a=-v^\dagger Mv,\qquad q=W^\dagger Mv .
\end{equation}
The direction $v$ is negative when $a>0$. The vector $q$ couples $v$ to the other directions and vanishes at $y_0$. For $a>0$, Haynsworth's inertia formula counts the negative eigenvalues,
\begin{equation*}
  \#_{\rm neg}(M)=1+\#_{\rm neg}\big(M_{WW}+qq^\dagger/a\big) .
\end{equation*}
The coupling adds the positive matrix $qq^\dagger/a$, so it makes a second negative direction harder to find. Two statements, each proven for every $y$ in $\mathcal F$, therefore imply $\omega_2<w$:

(A) \emph{The first direction is negative}: $a(y)\ge\mu>0$. Since $a(y)$ is linear, its minimum $\mu$ over $\mathcal F$ is one semidefinite program.

(B) \emph{A second direction is negative}: $M_{WW}+qq^\dagger/a$ has a negative eigenvalue.

\emph{Statement (B).} A matrix has a negative eigenvalue if its trace with some $X\succeq0$ is negative. Since $a\ge\mu$, it is enough to find one $X\succeq0$ with
\begin{equation}
  \sup_{y\in\mathcal F}\Big[\mathrm{tr}\,X M_{WW}(y)+\mu^{-1}\,q(y)^\dagger X q(y)\Big]<0 .
  \label{eq:joint}
\end{equation}
To find $X$ we apply the program of the lowest level to the block $M_{WW}$: we minimize the energy $e(y)$ subject to $M_{WW}(y)\succeq0$ and to the conditions (i)--(iv), without the cap. Let $e_*$ be the minimum and $X$ the multiplier of the constraint $M_{WW}\succeq0$. Then $\mathrm{tr}\,XM_{WW}(y)\le e(y)-e_*\le e_{\rm var}-e_*$ for every $y$ in $\mathcal F$, which is negative when $e_*$ exceeds the cap.

The second term of \eqref{eq:joint} is positive and quadratic in $y$, so \eqref{eq:joint} is not yet a semidefinite program. We choose vectors $z_l$ and a small $\epsilon$ with $X\preceq\sum_l z_lz_l^\dagger+\epsilon$, and define $s_l(y)=z_l^\dagger q(y)$, which are linear in $y$. Then
\begin{equation*}
  q^\dagger Xq\le\sum_l |s_l|^2+\epsilon|q|^2 .
\end{equation*}
Let $s_0$ be the largest of the $s_l$. Where $s_0^2$ is large, $\mathrm{tr}\,XM_{WW}$ is also more negative, and the two effects compensate each other. If we bounded the two terms separately we would lose this compensation, and the bound would be weak. We therefore bound $s_0$ together with the first term, and only the other $s_l$ separately. For real $s_0$ (all moments entering $q$ are real when the vacuum is invariant under the antiunitary symmetry imposed in $\mathcal F$; otherwise $\Re s_0$ and $\Im s_0$ are bounded separately) we can make $s_0^2$ linear in $y$ by writing $s_0^2=\max_t(2ts_0-t^2)$, where the maximum is at $t=s_0$. Hence (B) holds if
\begin{equation}
\max_{|t|\le\bar s_0}\Big[h(t)-\frac{t^2}{\mu}\Big]+R<0\,,\qquad
h(t)=\sup_{y\in\mathcal F}\Big[\mathrm{tr}\,XM_{WW}(y)+\frac{2t}{\mu}\,s_0(y)\Big]\,,
\label{eq:jointgrid}
\end{equation}
where $\bar s_0=\sup_y|s_0(y)|$ and $R=\mu^{-1}\sup_y\big(\sum_{l\ge1}|s_l|^2+\epsilon|q|^2\big)$. The largest modulus of each $s_l$ and of each component of $q$ takes two semidefinite programs, and $R$ is bounded term by term.

\emph{The maximum over $t$.} For each $t$, $h(t)$ is the value of one semidefinite program. We compute it on a finite grid $-\bar s_0=t_0<\dots<t_J=\bar s_0$. The function $h$ is convex, because it is a supremum of functions linear in $t$. Replace each $h(t_j)$ by a certified upper bound $H_j\ge h(t_j)$ from a dual solution; by convexity, on $[t_j,t_{j+1}]$ $h$ lies below the chord $\ell_j$ through $(t_j,H_j)$ and $(t_{j+1},H_{j+1})$, so that
\begin{equation*}
\max_{|t|\le\bar s_0}\Big[h(t)-\frac{t^2}{\mu}\Big]\ \le\ \max_j\ \max_{t_j\le t\le t_{j+1}}\Big[\ell_j(t)-\frac{t^2}{\mu}\Big]\,.
\end{equation*}
The inner maximum is that of a parabola, and we compute it exactly. A finite number of certified programs thus proves $\omega_2<w$.

\emph{Higher levels.} For the $k$-th level we fix $k-1$ directions, the columns of a matrix $V$. The number $a$ becomes the matrix $-V^\dagger MV$, which must satisfy $-V^\dagger MV\succeq\mu$ on $\mathcal F$, and the couplings are bounded separately. We only sketch this case: unlike (A), the condition on $-V^\dagger MV$ is not a single semidefinite program, because its smallest eigenvalue is a concave function of $y$. The bounds of the main text need at most two levels in each channel.

Feynman's bound for superfluid helium~\cite{Feynman:1954,FeynmanCohen:1956} divides by the static structure factor $\langle A^\dagger A\rangle$ instead of $\langle[A^\dagger,A]\rangle$. In infinite volume this is a sum of connected correlators at all distances, so it needs infinitely many moments, while the commutators in $S$ and $K$ need finitely many. The two forms are complementary: for his density operators $[\rho_k^\dagger,\rho_k]=0$, so $S$ vanishes and our form gives no bound.

\section{A minimal example: the anharmonic oscillator}\label{sec:aho}
We apply the method by hand to the anharmonic oscillator, and obtain an analytic bound on its first excited state. The Hamiltonian is
\[H=\tfrac12p^2+\tfrac12x^2+gx^4 ,\]
and we take the two operators $\mathcal O_1=x$ and $\mathcal O_2=p$. Their commutators with $H$ are
\[[H,x]=-ip\ ,\hspace{1 cm}[H,p]=i(x+4gx^3)\ ,\]
so that
\begin{equation}
  K-wS=\begin{pmatrix}1 & -iw\\ iw & 1+12g\langle x^2\rangle\end{pmatrix},
  \label{eq:x4pencil}
\end{equation}
which has a negative direction precisely when $w^2>1+12g\langle x^2\rangle$; by the counting
argument, $\omega_1<w$ for every such $w$. For $g=0$ the condition does not depend on the state:
$\omega_1\le1$ is exact, and the null vector at $w=1$ is the creation operator $x-ip$: (up to a normalization constant) this is the textbook harmonic-oscillator creation operator. For $g\neq0$
the bound depends on the vacuum through $\langle x^2\rangle$, which the conditions must bound from
above. Stationarity alone cannot do it: it is satisfied by every eigenstate, and $\langle x^2\rangle$
is unbounded over the excited states. This is the role of the energy cap. Stationarity of $xp+px$
gives the virial relation \[\langle p^2\rangle=\langle x^2\rangle+4g\langle x^4\rangle \ , \hspace{1 cm}\Rightarrow \hspace{1 cm}\langle H\rangle=\langle x^2\rangle+3g\langle x^4\rangle \ .\] 
Furthermore $\langle x^4\rangle\ge\langle x^2\rangle^2$. At $g=1$ we take as cap the Gaussian variational energy, $E_{\rm var}=13/16$. Then $\langle x^2\rangle+3\langle x^2\rangle^2\le13/16$, that is $\langle x^2\rangle\le(\sqrt{43}-2)/12$, and
\begin{equation}
  \omega_1<\sqrt{\sqrt{43}-1}\simeq2.357,
\end{equation}
to be compared with the exact gap $1.9341216$.

\begin{figure}[t]
\includegraphics[width=\columnwidth]{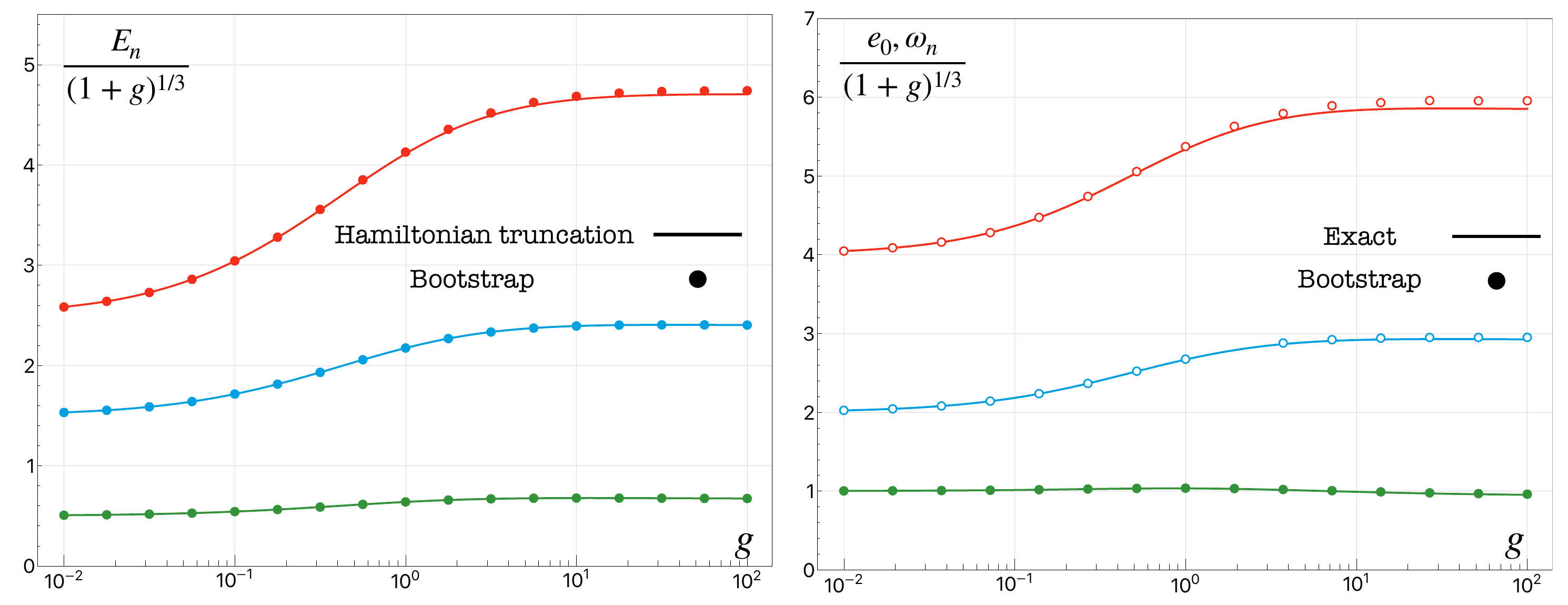}
\caption{Anharmonic oscillator in quantum mechanics and in matrix quantum mechanics (at infinite $N$). Left: the levels $E_0$, $E_1$, $E_2$ of the oscillator, from Hamiltonian truncation
(lines) and rigorous bounds (lower and upper for $E_0$, upper only for the excited levels) (dots) as a function of $g$. Right: the vacuum energy $e_0$ and the first two gaps $\omega_n$ of the matrix model, exact (lines) and numerical upper bounds (dots) as a function of $g$. Both are divided by $(1+g)^{1/3}$.}
\label{fig:aho}
\end{figure}

This is the crudest possible version: two operators and three inequalities. The full method
replaces each ingredient by a systematic one: we present the results in Fig. \ref{fig:aho} compared with numerical results from direct Hamiltonian truncation. The vacuum is described by the 25 moments
$\langle x^mp^n\rangle$ of even parity ($m+n$ even) with $m+2n\le12$, of which six remain free after stationarity and
hermiticity; they are constrained by positivity of the Gram matrix of the 16 operators $x^ap^b$
with $a+2b\le6$, by the ground-state condition $\langle A^\dagger[H,A]\rangle\ge0$ on the same
operators, and by a cap $E_{\rm var}$ given by the exact energy of a nine-term trial state
($E_{\rm var}-E_0=3\times10^{-12}$ at $g=1$). 
The ground-state condition is essential. With stationarity and positivity alone, the infimum of the energy over the moments compatible with (i) and (ii) is $0.6527$, however many moments we include. Adding moments then does not determine the vacuum, and the bounds do not converge to the exact levels.
At $g=1$ the same two operators $x$ and $p$, with the full
vacuum constraints in place of the three inequalities above, already give $\omega_1<2.0214$.

The very same procedure can be also performed in the matrix quantum mechanics case, e.g. the Hamiltonian \begin{equation}
    H = \operatorname{Tr}[P^2+X^2]+ \frac{g}{N}\operatorname{Tr}[X^4] \ ,
\end{equation}
for $N = \infty$. The model is exactly solvable, so the method can be tested against exact results; the comparison is provided in Fig. \ref{fig:aho}.

\section{The 't~Hooft model on three sites}\label{app:three}
This section shows every ingredient of the method at work on the smallest example that gives a bound for the 't~Hooft model. Everything is done by hand. We use the Hamiltonian \begin{equation}\label{eq:H2d}
H={}-t\sum_n\big(c_n^\dagger U_nc_{n+1}+\text{h.c.}\big)
+m\sum_n(-1)^n c_n^\dagger c_n+\frac{g^2}{4}\sum_n\operatorname{Tr} E_n^2 ,
\end{equation} with $t=\tfrac12$, and write
$\sigma=\lambda/4$ for the energy of one link of flux.

\begin{figure}[t]
\centering
\begin{tikzpicture}[x=1.15cm,y=0.78cm,
  odd/.style={circle,fill=black,inner sep=1.8pt},
  even/.style={circle,draw=black,fill=white,inner sep=1.8pt},
  str/.style={line width=1.5pt,red!75!black},
  lnk/.style={gray!60,line width=0.5pt}]
\foreach \y/\lab/\txt in {0/(a)/{vacuum at $t=0$},-1/(b)/{density $n$},-2/(c)/{one-link string $s$},
                         -3/(d)/{two-link string $u$},-4/(e)/{flux $\Phi$}}{
  \node[left,font=\small] at (-0.35,\y) {\lab};
  \draw[lnk] (-0.25,\y)--(4.25,\y);
  \node[right,font=\small] at (4.35,\y) {\txt};
}
\foreach \y in {0,-1,-2,-3,-4}{\foreach \x in {0,2,4} \node[even] at (\x,\y) {}; \foreach \x in {1,3} \node[odd] at (\x,\y) {};}
\foreach \x in {0,...,4} \node[font=\scriptsize,above=2pt] at (\x,0) {$\x$};
\draw[blue!70!black,line width=1pt] (2,-1) circle (5pt);
\draw[str] (1,-2)--(2,-2);
\draw[str] (0,-3)--(2,-3);
\node[draw,fill=yellow!40,inner sep=1.5pt,font=\scriptsize] at (1.5,-4) {$E^2$};
\end{tikzpicture}
\caption{The words of this section on a piece of the chain. Filled circles: odd sites, occupied at $t=0$; open
circles: even sites, empty at $t=0$. (a) The strong-coupling vacuum. (b) The density of an even site, nonzero when quarks
hop. (c) A string of one link: a quark moved from site 1 to site 2, leaving an antiquark (a hole) at site 1, joined by one
link of flux. (d) A string of two links between even sites. (e) The electric energy of one link.}
\label{fig:three-words}
\end{figure}
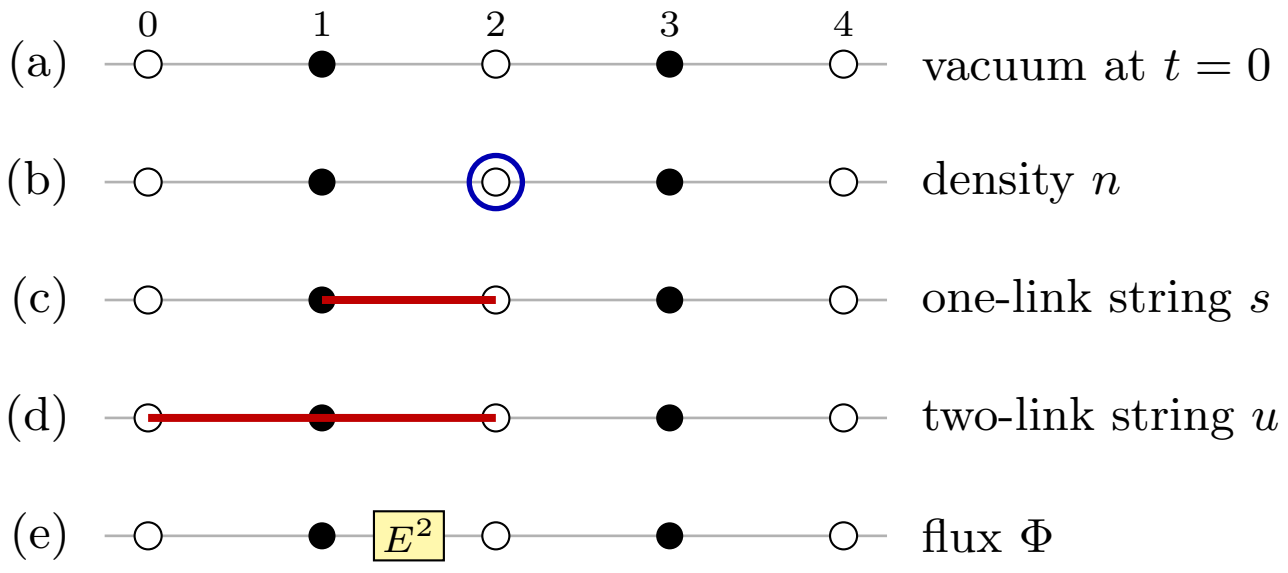

 The unknowns are vacuum expectation values of gauge-invariant words, divided by $N$. At $N=\infty$ the
words that matter here are of three kinds (Fig.~\ref{fig:three-words}). A \emph{density} is $\frac1N\langle c_x^\dagger c_x\rangle$,
the probability that site $x$ is occupied. A \emph{string} joins a quark at one site to an antiquark at another site
through the links in between, as $\frac1N\langle c_x^\dagger U_x\cdots U_{y-1}c_y\rangle$. A \emph{flux} word contains the
electric field, as $\langle\mathrm{tr}\,E_x^2\rangle/N^2$, the electric energy of one link in units of $\sigma$. In the
strong-coupling vacuum every odd site is filled and every even site is empty. The hopping $t$ lets a quark move from an odd
site to a neighboring even site, so in the true vacuum the even sites are filled with some probability $n$, and the strings
are nonzero.

The symmetries of the lattice reduce the unknowns on three neighboring sites (even, odd, even) to five numbers: the density
$n$ of the even sites (the odd sites have $1-n$, by the symmetry that shifts the chain by one site and exchanges quarks and
antiquarks); the one-link string $s$, the same on every link by reflection; the two-link string $u$ between the two even
sites; the flux $\Phi$; and one string $y$ with a letter $E$ on its link, which appears only in (i). The energy per site
and per color is
\begin{equation}
e=-2t\,s-\frac m2\,(1-2n)+\sigma\,\Phi\,.
\label{eq:three-e}
\end{equation}

\paragraph{The vacuum bootstrap.}
Now we need to impose the constraints (i)--(v) as explained in the main text.
\begin{enumerate}
    \item [(i)] Stationarity, $\langle[H,\mathcal O]\rangle=0$, for the one-link string $\mathcal O$ relates it to the longer string and to the flux word
$y$: $(2m+\sigma)s-2\sigma y=t(1-2n-2u)$. It brings in new unknowns and is not needed below.
\item[(ii)] Positivity. For the three fermion fields $c_0,c_1,c_2$ of Fig.~\ref{fig:three-words}, $\langle O^\dagger O\rangle\ge0$
for every combination $O$, and the same for the conjugate fields: no state is occupied less than zero times or more than once.
For the matrix of densities and strings
\begin{equation}
P=\begin{pmatrix}n&s&u\\ s&1-n&s\\ u&s&n\end{pmatrix},\qquad 0\preceq P\preceq\mathbf 1\,.
\end{equation}
On the combinations $c_0+c_2$ and $c_1$ the matrix $P$ reduces to $\left(\begin{smallmatrix}n+u&\sqrt2 s\\ \sqrt2 s&1-n\end{smallmatrix}\right)$,
and the two determinants give $2s^2\le(n+u)(1-n)$ and $2s^2\le n(1-n-u)$. Their smaller side is largest at $u=0$, so for every $u$
\begin{equation}
s^2\le\tfrac12\,n(1-n)\,.
\label{eq:three-pauli}
\end{equation}
With two sites only, the same argument gives the weaker $s^2\le n(1-n)$: the factor $\frac12$ says that the hole at an odd
site is shared by its two neighbors.
\item[ (iii)]Ground-state positivity gives $K\ge0$ for the matrix $K$ below. It holds automatically here.
\item[(iv)] Gauss' law. The flux leaving a site minus the flux entering it is the color charge $Q_x$ of the site,
$E_x-E_{x-1}=Q_x$. Squaring, and using $\mathrm{tr}(E_x+E_{x-1})^2\ge0$, gives $\mathrm{tr}\,Q_x^2\le2\,\mathrm{tr}\,E_x^2+2\,\mathrm{tr}\,E_{x-1}^2$.
At $N=\infty$ expectation values of products factorize, and $\langle\mathrm{tr}\,Q_x^2\rangle/N^2=n(1-n)$, the variance of the
charge. Hence
\begin{equation}
\Phi\ge\tfrac14\,n(1-n)\,:
\label{eq:three-gauss}
\end{equation}
a vacuum in which quarks fluctuate must pay for the flux between them.
\item[(v)]The cap: $e\le e_{\rm var}$, the energy of an explicit state. The simplest one is the strong-coupling vacuum, in which the odd sites are filled and there is no flux: $e_{\rm var}=-m/2$.
\end{enumerate}

\paragraph{The spectral condition.} Take one operator, the one-link string on every odd link, $A=\sum_{i\ \rm odd}c_{i+1}^\dagger
U_i^\dagger c_i$. Per cell and color, $S=\langle[A^\dagger,A]\rangle=1-2n$, since $U_iU_i^\dagger=1$ leaves the densities of the
two ends. The double commutator $K=\langle[A^\dagger,[H,A]]\rangle$ has one term for each term of $H$:
\begin{equation}
K=2m\,S+4t\,s+\sigma S^2\,.
\label{eq:three-K}
\end{equation}
The mass term counts the cost $2m$ of moving a quark from an odd to an even site. The hopping moves either end of the string
by one site, and commuting back with $A^\dagger$ closes each of the four moves into a one-link string. The electric term needs
Gauss' law, which expresses the electric field through the charges, and factorization; a short computation gives $\sigma S^2=\sigma S-2\sigma nS$:
one link of flux, $\sigma S$, less a correction from the quarks already present in the vacuum. 
By the sum rule~\eqref{eq:spec}, the
lightest meson obeys $\omega_1\le K/S$ in the true vacuum:
\begin{equation}
\omega_1\le w(n,s)=2m+\sigma(1-2n)+\frac{4t\,s}{1-2n}\,.
\label{eq:three-w}
\end{equation}
At $t=0$ the vacuum has $n=s=0$ and $w=2m+\sigma$, the energy of a string of one link, which is then exact.

 We do not know $n$ and $s$, so we take the largest value of (\ref{eq:three-w}) over all the values allowed by
(i)--(v). It grows with $s$, so $s$ sits at the upper end of (\ref{eq:three-pauli}). It grows without limit as $n\to\frac12$,
where the operator $A$ has zero norm, so the bound exists only if the cap keeps $n$ away from $\frac12$. By (\ref{eq:three-pauli})
and (\ref{eq:three-gauss}), the energy (\ref{eq:three-e}) is at least
\begin{equation}
g(n)=-\sqrt2\,t\sqrt{n(1-n)}-\frac m2(1-2n)+\frac\sigma4\,n(1-n)\,,
\end{equation}
so the cap requires $g(n)\le e_{\rm var}$, that is $n\le n_*$. Then
\begin{equation}
\omega_1\le\max_{0\le n\le n_*}\Big[2m+\sigma(1-2n)+\frac{2\sqrt2\,t\sqrt{n(1-n)}}{1-2n}\Big]\,.
\label{eq:three-bound}
\end{equation}

As an example take $\lambda=12$ and $m=m_0/2$, i.e.\ $am_0=1.382$, $m=0.691$, $\sigma=3$. The bounds above
give $n_*=0.239$, and (\ref{eq:three-bound}) gives $\omega_1 \le 4.4693$, i.e.\ $M/m_0<3.234$, against the exact lattice value
$3.143$: $2.9\%$ above it. In the true vacuum, $n=0.0241$ and $s=0.1077$, and the same operator
gives $K/S=4.464$; the remaining $0.005$ is the price of not knowing the vacuum. Here the worst point is not at the edge $n_*$
but inside the allowed range, at $n=0.016$, where the level line of $w$ is tangent to the positivity curve: the cap only has to
keep $n$ away from $\frac12$, and the crude state of Fig.~\ref{fig:three-words}(a) already gives the same bound as the
near-exact variational state of the main text. Each of the other ingredients is needed. With two sites instead of three the
bound is $\omega_1\le 11.911$; without Gauss' law (\ref{eq:three-gauss}) the cap no longer excludes $n=\frac12$, and there is no
bound at all.

With the same cap the three-site bound lies $1.8\%$ above the exact lattice value at $\lambda=16$ and $63\%$ above it at $\lambda=8$,
and gives nothing below $\lambda\simeq6.4$ ($am_0\simeq1.0$). A better cap helps as the coupling decreases: with the near-exact
variational energy of the main text the bound at $\lambda=8$ improves to $7.6\%$, and it extends down to $\lambda\simeq2.7$
($am_0\simeq0.66$). Below that no cap helps, because of the size of the meson: near the continuum it extends over about
$1/(am_0)$ sites, and three sites cannot hold it. The bounds of the main text use strings of $L_0\ge4.4/(am_0)$ links,
the
electric words that come with them, and the conditions (i)--(v) on all of them; nothing else changes. There, for convexity, each product $y_iy_j$ of two expectation values is replaced by a new unknown $Y_{ij}$, subject to $\begin{pmatrix}1&y^T\\ y&Y\end{pmatrix}\succeq0$; the conditions are linear in $(y,Y)$, and every factorized point $Y=yy^T$ remains allowed.

\section{Operators in adjoint QCD$_2$ and in $2+1$ dimensions}\label{sec:words}
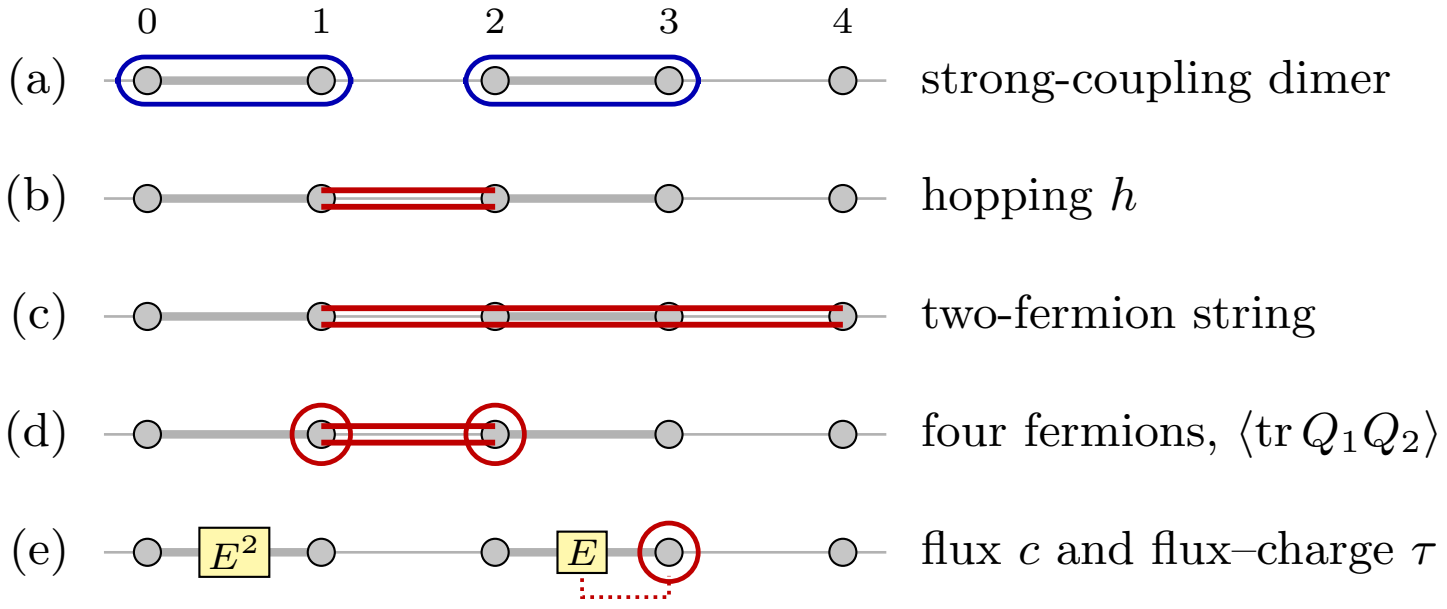
\begin{figure}[t]
\centering
\begin{tikzpicture}[x=1.15cm,y=0.78cm,
  site/.style={circle,draw=black,fill=gray!45,inner sep=1.8pt},
  loopw/.style={line width=1.1pt,red!75!black},
  lnk/.style={gray!60,line width=0.5pt},
  strong/.style={gray!60,line width=1.6pt}]
\foreach \y/\lab/\txt in {0/(a)/{strong-coupling dimer},-1/(b)/{hopping $h$},-2/(c)/{two-fermion string},
                         -3/(d)/{four fermions, $\langle\mathrm{tr}\,Q_1Q_2\rangle$},-4/(e)/{flux $c$ and flux--charge $\tau$}}{
  \node[left,font=\small] at (-0.35,\y) {\lab};
  \draw[strong] (0,\y)--(1,\y); \draw[lnk] (1,\y)--(2,\y); \draw[strong] (2,\y)--(3,\y); \draw[lnk] (3,\y)--(4,\y);
  \draw[lnk] (-0.25,\y)--(0,\y); \draw[lnk] (4,\y)--(4.25,\y);
  \node[right,font=\small] at (4.35,\y) {\txt};
}
\foreach \x in {0,2} \draw[blue!70!black,line width=0.9pt,rounded corners=5pt] (\x-0.17,-0.2) rectangle (\x+1.17,0.2);
\foreach \y in {0,-1,-2,-3,-4}{\foreach \x in {0,...,4} \node[site] at (\x,\y) {};}
\foreach \x in {0,...,4} \node[font=\scriptsize,above=3pt] at (\x,0.12) {$\x$};
\draw[loopw] (1,-1+0.07)--(2,-1+0.07); \draw[loopw] (1,-1-0.07)--(2,-1-0.07);
\draw[loopw] (1,-2+0.07)--(4,-2+0.07); \draw[loopw] (1,-2-0.07)--(4,-2-0.07);
\draw[loopw] (1,-3+0.07)--(2,-3+0.07); \draw[loopw] (1,-3-0.07)--(2,-3-0.07);
\foreach \x in {1,2} \draw[red!75!black,line width=0.9pt] (\x,-3) circle (5.5pt);
\node[draw,fill=yellow!40,inner sep=1.5pt,font=\scriptsize] at (0.5,-4) {$E^2$};
\node[draw,fill=yellow!40,inner sep=1.5pt,font=\scriptsize] at (2.5,-4) {$E$};
\draw[red!75!black,line width=0.9pt] (3,-4) circle (5.5pt);
\draw[red!75!black,line width=0.7pt,densely dotted] (2.5,-4.22)--(2.5,-4.38)--(3,-4.38)--(3,-4.2);
\end{tikzpicture}
\caption{The words of adjoint QCD$_2$ on a piece of the chain. Every site carries an adjoint Majorana fermion $X_n$ (gray); thick and
thin links have hopping $1+m$ and $1-m$. (a) The strong-coupling dimer: each pair of sites on an even link is a color singlet, and
the even links carry its flux. (b) The hopping $h$ of one link, $i\,\mathrm{tr}\,X_1U_1X_2U_1^\dagger$, a closed loop: the fermion of the
adjoint carries two color indices. (c) A string of three links between two fermions; these strings create the bosons. (d) The
correlation of the charges $Q_n=X_nX_n-\mathrm{const}$ of two sites (circles), a single loop with four fermions, which does not
factorize at $N=\infty$. (e) The electric energy of one link, and the correlation $\tau$ between the flux entering a site and its
charge.}
\label{fig:words-adj}
\end{figure}

\begin{figure}[t]
\centering
\begin{tikzpicture}[scale=0.62,
  odd/.style={circle,fill=black,inner sep=1.4pt},
  even/.style={circle,draw=black,fill=white,inner sep=1.4pt},
  str/.style={line width=1.4pt,red!75!black},
  wl/.style={line width=1.4pt,blue!70!black},
  lnk/.style={gray!60,line width=0.4pt}]
\foreach \px/\py/\lab/\txt in {0/0/(a)/{vacuum at $t=0$},4.6/0/(b)/{one-link string},9.2/0/(c)/{longer string},
                               0/-4.5/(d)/{string with $E$},4.6/-4.5/(e)/{Wilson loops},9.2/-4.5/(f)/{flux of a link}}{
  \begin{scope}[shift={(\px,\py)}]
    \foreach \i in {0,1,2,3}{\draw[lnk] (\i,-0.3)--(\i,3.3); \draw[lnk] (-0.3,\i)--(3.3,\i);}
    \node[font=\scriptsize,anchor=south west] at (-0.4,3.3) {\lab\ \txt};
  \end{scope}
}
\begin{scope}[shift={(4.6,0)}] \draw[str] (1,1)--(2,1); \end{scope}
\begin{scope}[shift={(9.2,0)}] \draw[str] (0,1)--(2,1)--(2,2); \end{scope}
\begin{scope}[shift={(0,-4.5)}] \draw[str] (1,1)--(1,2)--(3,2);
  \node[draw,fill=yellow!40,inner sep=1pt,font=\tiny] at (1,1.5) {$E$}; \end{scope}
\begin{scope}[shift={(4.6,-4.5)}] \draw[wl] (0,0) rectangle (1,1); \draw[wl] (1,2) rectangle (3,3); \end{scope}
\begin{scope}[shift={(9.2,-4.5)}] \node[draw,fill=yellow!40,inner sep=1pt,font=\tiny] at (1.5,1) {$E^2$}; \end{scope}
\foreach \px/\py in {0/0,4.6/0,9.2/0,0/-4.5,4.6/-4.5,9.2/-4.5}{
  \begin{scope}[shift={(\px,\py)}]
    \foreach \i in {0,1,2,3}{\foreach \j in {0,1,2,3}{
      \pgfmathtruncatemacro{\pp}{mod(\i+\j,2)}
      \ifnum\pp=1 \node[odd] at (\i,\j) {}; \else \node[even] at (\i,\j) {}; \fi}}
  \end{scope}}
\end{tikzpicture}
\caption{The words in $2+1$ dimensions on a piece of the square lattice. Filled circles: sites of the odd sublattice, occupied at
$t=0$; open circles: even sites, empty at $t=0$. (a) The strong-coupling vacuum. (b) A string of one link, quark on an even site and
antiquark on the odd site next to it: these create the lightest mesons at strong coupling. (c) A string of three links, along a path that turns. (d) A string of three links with
the electric field inserted on one of its links. (e) Wilson loops: a plaquette and a $1\times2$ loop; the glueball bounds use the plaquette. (f) The electric energy of one link. In $1+1$ dimensions Gauss' law expresses (d)--(f) through the quarks; here they are
unknowns of their own, because flux can circulate around a plaquette.}
\label{fig:words-2p1}
\end{figure}
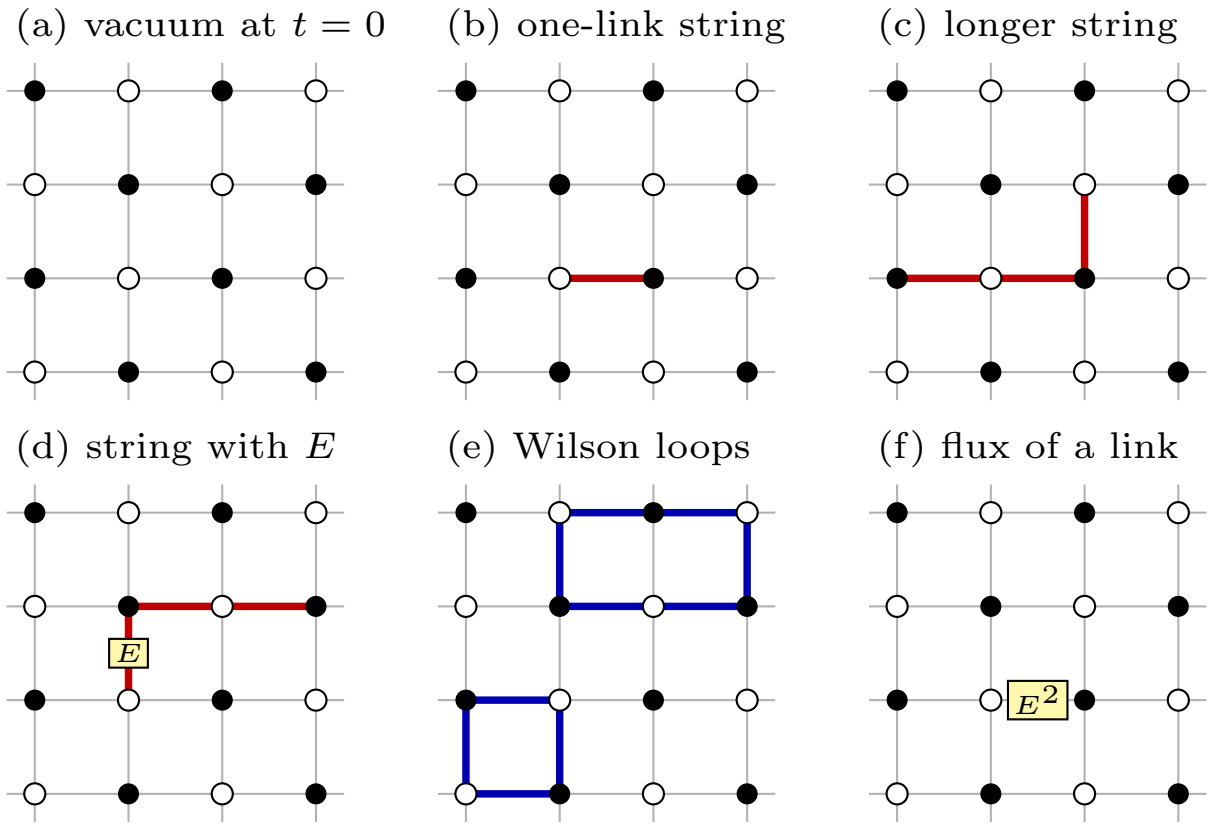

Adjoint QCD$_2$ and the theories in $2+1$ dimensions are treated in the same way as the 't~Hooft model on three sites: the unknowns are
normalized vacuum expectation values of gauge-invariant words, constrained by (i)--(v), and the spectral condition is applied to a
few of them. What changes is the list of words, shown in Figs.~\ref{fig:words-adj} and \ref{fig:words-2p1}.

\emph{Adjoint QCD$_2$.} Each site carries a Majorana fermion in the adjoint, an $N\times N$ traceless matrix $X_n$, and the mass enters
as a staggering of the hopping, $1+m$ on even links and $1-m$ on odd ones. Two things differ from the quark model. First, a fermion in
the adjoint carries two color indices, so a gauge-invariant word is a closed loop: the simplest one,
$\mathrm{tr}\,X_kU\cdots U\,X_l\,U^\dagger\cdots U^\dagger$, goes from $k$ to $l$ along the links and comes back, and for neighboring sites it is the hopping $h$ of
the Hamiltonian. These two-fermion strings play the role of the strings $c^\dagger U\cdots Uc$ of the 't~Hooft model; the
bosons are created by combinations of them, at most $37$ in the main text. Second, a site is never empty: its charge
$Q_n=X_nX_n-\mathrm{const}$ is quadratic in the fermions and has the same size in every state, so every site sources flux, and the
correlation of two charges is a word with four fermions. At $N=\infty$ such a word is a single loop of its own and does not factorize
into two-fermion strings, so it is a new unknown. Gauss' law then ties the flux of a link to the charges and to the flux--charge
words $\tau$. The simplest state at strong coupling, the dimer of Fig.~\ref{fig:words-adj}(a), pairs the sites into color singlets on
the even links, which carry all the flux; for the cap we use instead a Gaussian state of the fermions on large blocks of sites.

\emph{$2+1$ dimensions.} The quarks are as in the 't~Hooft model: in the strong-coupling vacuum the sites of one sublattice are
filled and those of the other are empty, the words are densities and open strings $\psi_x^\dagger U_G\psi_y$ along a path $G$ of
links, and at strong coupling the lightest mesons are created by the strings of one link, in five channels of the lattice symmetry; for the bounds we use strings of up to three links. What changes is the
glue. With four links at each site, Gauss' law fixes only the divergence of the flux: flux can circulate around a plaquette with no
charge anywhere. The Wilson loops $\mathrm{tr}\,U_C$ around closed paths $C$, the electric energy of a link, and the strings with an
electric field inserted on one of their links are therefore unknowns of their own, which in $1+1$ dimensions Gauss' law would have
expressed through the charges. For the glueball bounds we use the plaquette $\mathcal O$, summed over its images under the lattice symmetries, together with $i[H,\mathcal O]$. The cap is the energy of
the strong-coupling state in which each quark can hop to one of its four neighbors, dragging one link of flux.

\section{The $U(1)$ Schwinger model}\label{sec:schwinger}
The main focus of this Letter is gauge theories at infinite $N$, but the method is completely general and can be also used to solve finite $N$ models. As a proof of concept, where exact diagonalization (ED) of the same lattice
is available, we apply the method to QED$_2$ with one flavor ($N=1$). We use
the staggered Hamiltonian of~\cite{Dempsey:2022nys},
\begin{equation}
H=\frac{e^2a}{2}\sum_n\Big(L_n+\frac{\theta}{2\pi}\Big)^2
+m_{\rm lat}\sum_n(-1)^n\chi_n^\dagger\chi_n
-\frac{i}{2a}\sum_n\big(\chi_n^\dagger U_n\chi_{n+1}-{\rm h.c.}\big),
\label{eq:HSchwinger}
\end{equation}
with the shifted lattice mass $m_{\rm lat}=m-e^2a/8$. With this shift the
discrete chiral symmetry of the massless theory is exact on the lattice, and
the leading lattice artifacts in $m$ cancel~\cite{Dempsey:2022nys}.
We work at $\theta=0$ and $m=m_0/2$, with $m_0=e/\sqrt\pi$ the Schwinger boson
mass, and at lattice spacings $am_0=0.2$--$0.56$.
A rigorous upper bound on the vacuum energy is given by an infinite matrix
product state.
The operators we use, supported on at most three sites and odd under charge conjugation, are Hermitian, so for a single one $\langle[\mathcal O,\mathcal O]\rangle=0$. As for the oscillator of Sec.~\ref{sec:aho} and for the glueball of the main text, we therefore apply the spectral condition to the pair $\mathcal O$, $i[H,\mathcal O]$. With
\[G=\langle[\mathcal O,[H,\mathcal O]]\rangle=2\langle \mathcal O(H-E_0)\mathcal O\rangle \ , \hspace{1 cm} \ K_3=\langle[[H,[H,\mathcal O]],[H,\mathcal O]]\rangle=2\langle \mathcal O(H-E_0)^3\mathcal O\rangle \ ,\]
the matrix of the main text is
\[K-wS=\begin{pmatrix}G&-iwG\\ iwG&K_3\end{pmatrix},\]
which has a negative direction when $w^2>K_3/G$. Hence $\omega_{\min}^2\le K_3/G$ for any Hermitian operator $\mathcal O$ in a given channel, as also follows from
$K_3/G=\sum_n\omega_n^3|\langle n|\mathcal O|0\rangle|^2\big/\sum_n\omega_n|\langle n|\mathcal O|0\rangle|^2$.

\begin{figure}[t]
\includegraphics[scale = 0.5]{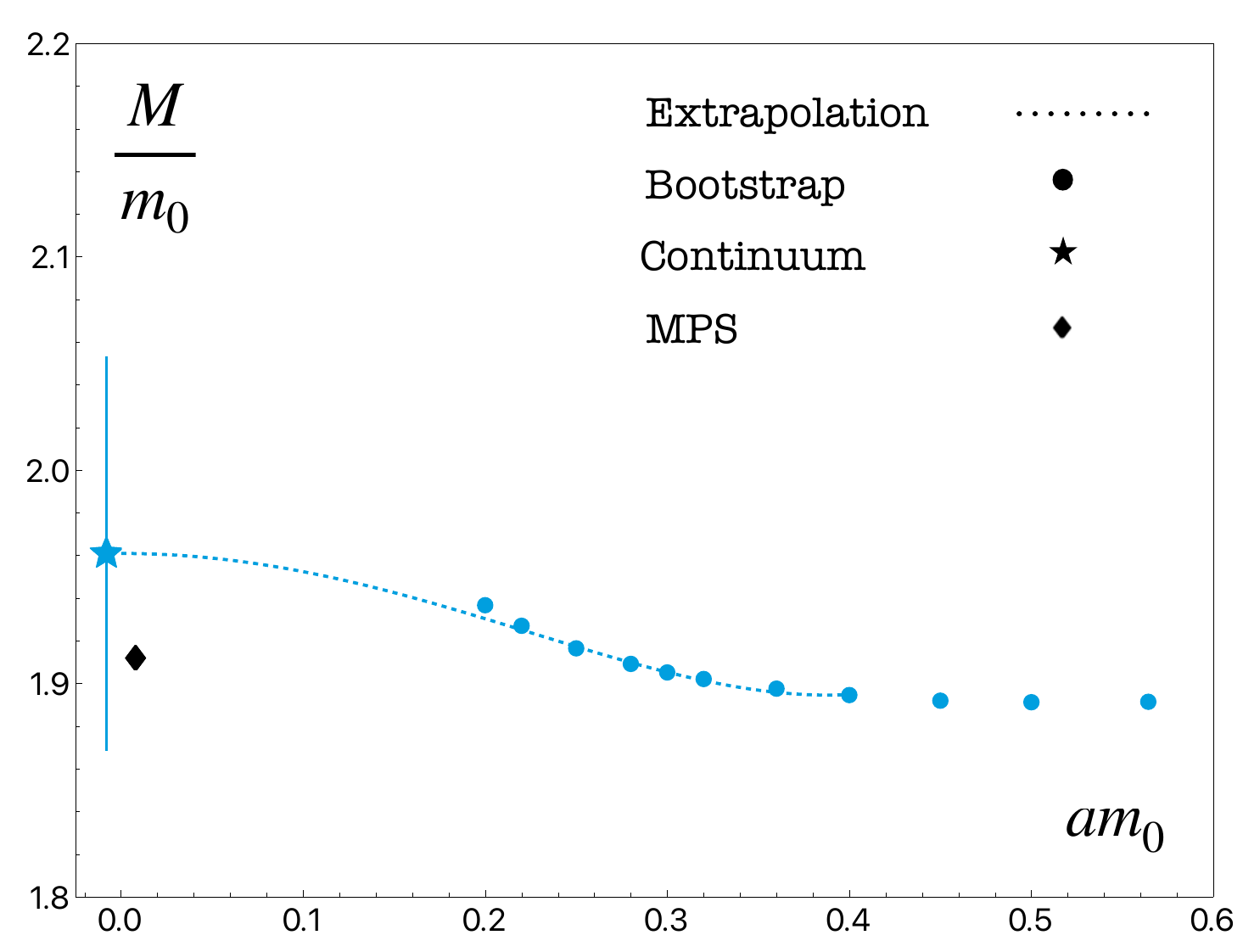}
\caption{Schwinger model with one flavor at $\theta=0$ and $m=m_0/2$, with $m_0=e/\sqrt\pi$. Upper bounds on
the mass of the lightest meson (dots) and their continuum extrapolation (star, with total error); the diamond is
the continuum matrix-product-state result of Ref.~\cite{Banuls:2013jaa}, interpolated to this mass.}
\label{fig:schwinger}
\end{figure}

Since $G$ and $K_3$ are commutators of local operators, they are finite sums of expectation values on a few neighboring sites. The bounds are verified in exact rational arithmetic for the theory in which the electric flux on the links of the window is restricted to $|L|\le3$; this truncation may exclude the true vacuum, so for the full theory they hold under the assumption that its weight at $|L|\ge4$ is negligible. In the exact diagonalization of rings of $8$ to $12$ sites, the probability of $|L|\ge4$ is below $10^{-19}$.
 The bounds on the lightest meson, shown in Fig.~\ref{fig:schwinger}, lie within $0.1\%$ of the
exact lattice level for $am_0\gtrsim0.36$ and within $1.6\%$ at $am_0=0.2$; extrapolated to the
continuum they give $M/m_0=1.96(9)$, in agreement with the matrix-product-state value $1.912$~\cite{Banuls:2013jaa}.
For comparison, the same extrapolation applied to the exact lattice levels gives $M/m_0=1.9121(5)$.

\section{The vacuum bootstrap}\label{app:vacuum}
The vacuum bootstrap is described in the main text. The true vacuum lies in the allowed set defined by the conditions (i)--(iv),
and its energy lies below the cap (v), the energy $e_{\rm var}$ of an explicit trial state. The lowest energy over the allowed set,
without the cap, is a lower bound on the vacuum energy $e_0$; the cap is an upper bound, by the variational principle. Below we say,
model by model, which trial state gives the cap and how the lower bound is obtained. 
Table~\ref{tab:vacuum} lists both.
 Lower bounds are rounded down and caps up at the last digit shown.

\emph{The 't~Hooft model.} At $N=\infty$ the vacuum is a color-singlet Slater determinant, the solution of a Hartree--Fock problem, so we take a Slater determinant as trial state. We cut the chain into blocks of about $2\times10^{15}$ sites with no flux between them. In each block we fill one orbital for every two sites, and each orbital is non-zero only on $66$ to $98$ neighboring sites. The values of the orbitals are rational numbers, chosen such that the orbitals are exactly orthonormal. The energy can then be computed exactly, as a rational number, and we round it up. It lies within $10^{-9}$ of the vacuum energy $e_0$, which is known in this model and is listed in the table. The lower bound is the minimum of the energy over the allowed set used for the meson bounds of the main text. It lies between $10^{-9}$ and $3\times10^{-7}$ below $e_0$, and its dual solution is checked in exact rational arithmetic.

\emph{Adjoint QCD$_2$.} No exact vacuum is known. The trial state cuts the chain into blocks of $B=1024$ or $2048$ sites with no flux
between them, and puts the fermions of each block in a Gaussian (Slater-type) state whose two-point function is the same for every
color, $\langle\chi_i^A\chi_j^B\rangle=\delta^{AB}G_{ij}$; such a state is a color singlet. Its energy follows from Wick's theorem and
from Gauss' law inside the block, and $G$ is optimized numerically. Doubling $B$ from $1024$ to $2048$ lowers the cap by about
$2\times10^{-5}$. The lower bound uses the words with up to four fermions on three neighboring sites (two at $\lambda=1$, $y=1$), Gauss'
law imposed also at the neighboring sites, and the antiunitary symmetry of the vacuum to halve every block. 

\emph{$2+1$ dimensions.} At $N=\infty$ the quarks contribute to the energy at order $N$ and the glue at order $N^2$. The vacuum of the glue therefore does not depend on the quarks, and there are two separate problems. We assume factorization and a unique vacuum, invariant under the lattice symmetries.

\emph{The glue.} We solve pure Yang--Mills theory, which also gives the glueball bounds. We impose the planar loop equations, Gauss' law and the positivity of the Gram matrix of $85$ words at a site. We then divide the possible values of the plaquette, $w_p=\langle\mathrm{tr}\,U_p\rangle/N$, into small intervals, and compute the lowest energy compatible with each of them. If it lies above the glue cap, the interval is excluded. What remains is a certified interval for $w_p$ at every coupling, whose ends are checked in exact rational arithmetic. The glue cap is the energy of the best product of single-plaquette states in axial gauge. It follows from an exactly solvable one-plaquette problem and equals $-2/\lambda^3$ at leading order. The lower bound on the glue energy is the bootstrap value at $\lambda=10$ and $20$. At the other couplings we quote the analytic bound obtained by sharing the electric energy of each link equally between its two plaquettes.

\begin{figure}[t]
\centering
\includegraphics[scale = 0.4]{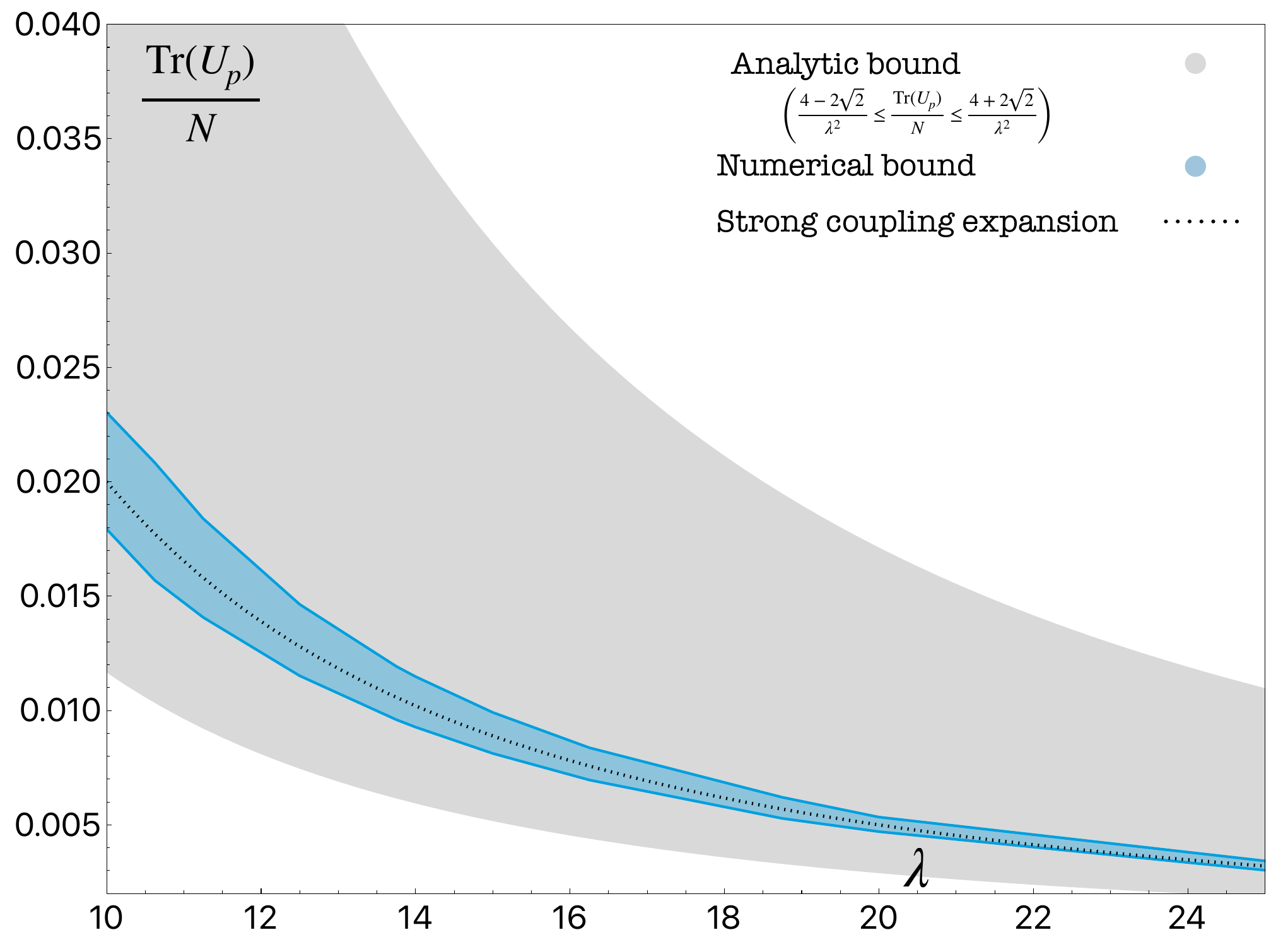}
\caption{Plaquette $\langle\mathrm{tr}\,U_p\rangle/N$ of $2+1$-dimensional lattice Yang--Mills theory at $N=\infty$, as a function of
$\lambda=a\,g^2N$. Blue: certified interval from the vacuum bootstrap. 
Gray: estimate $(4-2\sqrt2)/\lambda^2\lesssim w_p\lesssim(4+2\sqrt2)/\lambda^2$ from single plaquettes at leading order in $1/\lambda$, without the bootstrap.
 Dotted: leading strong-coupling value $2/\lambda^2$.}
\label{fig:plaquette}
\end{figure}

\emph{An estimate without the bootstrap.} The gray band in Fig.~\ref{fig:plaquette} shows what single plaquettes alone say about $w_p$. Let $\kappa$ be the coefficient of the magnetic term, i.e.\ replace $N/\lambda\to N\kappa$ in front of $\sum_p(\mathrm{tr}\,U_p+\mathrm{h.c.})$, and let $e_0(\kappa)$ be the vacuum energy per plaquette per $N^2$. By the Hellmann--Feynman theorem $w_p=-\frac12\,\partial e_0/\partial\kappa$ at $\kappa=1/\lambda$. At leading order in $1/\lambda$ the energy lies in the interval $-4\kappa^2/\lambda\le e_0\le-2\kappa^2/\lambda$: the upper end is the energy of a product of single-plaquette states, and the lower end is obtained by sharing the electric energy of each link between its two plaquettes. Since $e_0(\kappa)$ is concave, being a minimum of functions linear in $\kappa$, its slope lies between two difference quotients,
\begin{equation*}
\frac{e_0(\kappa-h)-e_0(\kappa)}{2h}\ \le\ w_p\ \le\ \frac{e_0(\kappa)-e_0(\kappa+h)}{2h}\qquad\text{for every }h>0\,.
\end{equation*}
We insert the two ends of the interval for $e_0$ and choose the best value, $h=\kappa/\sqrt2$, which gives
\begin{equation}
\frac{4-2\sqrt2}{\lambda^2}\ \lesssim\ w_p\ \lesssim\ \frac{4+2\sqrt2}{\lambda^2}\,.
\end{equation}
This is an estimate and not a rigorous bound, because we used the energies at leading order in $1/\lambda$. The interval from the bootstrap is rigorous, $10$ to $22$ times narrower, and contains the leading strong-coupling value $2/\lambda^2$ at every coupling.

\emph{The quarks.} The cap for the quarks is the energy of a state in which every quark can hop to each of its four neighbors with amplitude $\mathrm a$, dragging one link of flux. We obtain it by acting with $\exp\big(\mathrm a\sum_{\langle xy\rangle}\eta_{xy}\psi_x^\dagger U_{xy}\psi_y\big)$ on the strong-coupling vacuum of the quarks, times the vacuum of the glue, and normalizing the result for every configuration of the links. The amplitude $\mathrm a$ is close to its strong-coupling value, and the energy is computed in exact rational arithmetic and rounded up. We do not bound the quark energy from below. What enters the meson bounds is the certified interval of $w_p$ and that of the occupation of the even sites. The quark mass is $am=\lambda/40$, except at $\lambda=7$ and $14$, where we used $am=0.171875$ and $0.34375$. This is why the quark cap in the table is not monotonic at $\lambda=14$.

\begin{table}
\caption{
Bounds on the vacuum energy: lower bound from the vacuum bootstrap (rounded down) and cap $e_{\rm var}$, the energy of the trial state described above (rounded up). In $2+1$ dimensions we list the points with $\lambda\ge 10$; at $\lambda=14$ the quark mass is $am=0.34375$.}\label{tab:vacuum}
\small
\setlength{\tabcolsep}{8pt}
\begin{tabular}{ccccc}
\hline\hline
\multicolumn{5}{l}{\emph{Lattice 't~Hooft model}, $m=m_0/2$; energy per site and color} \\
$am_0$ & $\lambda$ & lower bound & cap $e_{\rm var}$ & exact $e_0$ \\ \hline
$0.2$ & $0.2513$ & $-0.3142635618$ & $-0.3142632491$ & $-0.3142632494$ \\
$0.22$ & $0.3041$ & $-0.3136548303$ & $-0.3136547059$ & $-0.3136547068$ \\
$0.23$ & $0.3324$ & $-0.3133482277$ & $-0.3133481354$ & $-0.3133481356$ \\
$0.25$ & $0.3927$ & $-0.3127349024$ & $-0.3127347946$ & $-0.3127347947$ \\
$0.28$ & $0.4926$ & $-0.3118279636$ & $-0.3118278672$ & $-0.3118278673$ \\
$0.3$ & $0.5655$ & $-0.3112422710$ & $-0.3112421535$ & $-0.3112421536$ \\
$0.32$ & $0.6434$ & $-0.3106796971$ & $-0.3106796075$ & $-0.3106796076$ \\
$0.34$ & $0.7263$ & $-0.3101472764$ & $-0.3101471685$ & $-0.3101471685$ \\
$0.36$ & $0.8143$ & $-0.3096516668$ & $-0.3096516230$ & $-0.3096516230$ \\
$0.4$ & $1.0053$ & $-0.3087977338$ & $-0.3087977070$ & $-0.3087977070$ \\
$0.45$ & $1.2723$ & $-0.3080538357$ & $-0.3080537991$ & $-0.3080537991$ \\
$0.5$ & $1.5708$ & $-0.3077567933$ & $-0.3077567765$ & $-0.3077567765$ \\
$0.5642$ & $2$ & $-0.3081623619$ & $-0.3081623602$ & $-0.3081623603$ \\
\hline\hline
\multicolumn{5}{l}{\emph{Lattice adjoint QCD$_2$}; energy per site per $N^2$} \\
$\lambda$ & lower\footnote{The spectral bounds in those cases use only the cap, so we computed the lower bound at four couplings only, as a check of the cap; in the other models it comes with the spectral computation.}, $y=1$ & cap, $y=1$ & lower, $y=\frac14$ & cap, $y=\frac14$ \\ \hline
$1$ & $-0.14960727$ & $-0.14956025$ & $-0.13055948$ & $-0.13049820$ \\
$0.85$ & --- & $-0.15138784$ & --- & $-0.13440926$ \\
$0.7$ & $-0.15313176$ & $-0.15310462$ & $-0.13845967$ & $-0.13836615$ \\
$0.6$ & --- & $-0.15418390$ & --- & $-0.14103738$ \\
$0.5$ & $-0.15524933$ & $-0.15520472$ & $-0.14389483$ & $-0.14374576$ \\
$0.42$ & --- & $-0.15597591$ & --- & $-0.14594726$ \\
$0.35$ & --- & $-0.15661431$ & --- & $-0.14792750$ \\
$0.3$ & --- & $-0.15704670$ & --- & $-0.14935329$ \\
$0.25$ & $-0.15760718$ & $-0.15745821$ & $-0.15117951$ & $-0.15080633$ \\
$0.21$ & --- & $-0.15777130$ & --- & $-0.15199175$ \\
$0.18$ & --- & $-0.15799567$ & --- & $-0.15289816$ \\
$0.15$ & --- & $-0.15822934$ & --- & $-0.15382232$ \\
$0.12$ & --- & $-0.15843503$ & --- & $-0.15476966$ \\
$0.1$ & --- & $-0.15856587$ & --- & --- \\
\hline\hline
\multicolumn{5}{l}{\emph{$2+1$ dimensions}: pure YM, energy per plaquette per $N^2$; QCD quarks, $am=\lambda/40$ ($0.34375$ at $\lambda=14$), per site and color} \\
$\lambda$ & YM plaquette $w_p$ & YM, lower & YM, cap & QCD quark cap \\ \hline
$10$ & $[0.0179278,\,0.0230356]$ & $-0.00204903$ & $-0.00200020$ & $-0.266668027$ \\
$10.625$ & $[0.0156846,\,0.0208305]$ & $-0.00333588$ & $-0.00166754$ & $-0.268346736$ \\
$11.25$ & $[0.0140723,\,0.0183892]$ & $-0.00281004$ & $-0.00140475$ & $-0.270459512$ \\
$12.5$ & $[0.0115172,\,0.0146408]$ & $-0.00204834$ & $-0.00102404$ & $-0.275841796$ \\
$13.75$ & $[0.0096003,\,0.0119325]$ & $-0.00153887$ & $-0.00076936$ & $-0.282555632$ \\
$14$ & $[0.0092733,\,0.0114816]$ & $-0.00145788$ & $-0.00072888$ & $-0.281184380$ \\
$15$ & $[0.0081230,\,0.0099162]$ & $-0.00118528$ & $-0.00059260$ & $-0.290386625$ \\
$16.25$ & $[0.0069624,\,0.0083727]$ & $-0.00093224$ & $-0.00046609$ & $-0.299157834$ \\
$17.5$ & $[0.0060387,\,0.0078126]$ & $-0.00074639$ & $-0.00037318$ & $-0.308723407$ \\
$18.75$ & $[0.0052806,\,0.0062041]$ & $-0.00060684$ & $-0.00030340$ & $-0.318963105$ \\
$20$ & $[0.0047032,\,0.0053394]$ & $-0.00025614$ & $-0.00025000$ & $-0.329777664$ \\
$25$ & $[0.0030166,\,0.0034233]$ & $-0.00025601$ & $-0.00012800$ & $-0.377335086$ \\
\hline\hline
\end{tabular}
\end{table}

\section{Continuum extrapolations}\label{sec:continuum}
\emph{The 't~Hooft model.}  To each bound $w$ we associate an estimate $\delta$ of its distance from the true lattice level, namely its change at the previous precision step (a longer window or a larger operator basis). The continuum fits use the bounds at $am_0\le0.4$, with error $\delta$. For $n=1,2$ each bound is weighted by $1/\delta^2$. For $n=3,4$ the fits are unweighted and use the spacings $0.22\le am_0\le0.4$: nine for $n=3$ and eight for $n=4$, where the point $am_0=0.23$ is left out because its bound, $M/m_0<7.00$, lies $32\%$ above the exact lattice level. For the bounds that enter the fits we never use $L_0\,am_0<4.4$; Fig.~2 of the main text also shows $L_0=4$ and $8$ at smaller $am_0$. The quoted error combines in quadrature the error of the fit, the change when a term $(am_0)^2\log(am_0)$ is added, and the change when the range of $am_0$ is varied. The exact lattice levels of Table~I of the main text are extrapolated with the same fit.

\emph{Decay constants and couplings.} The fits of Table~II of the main text differ from those of the masses, and between its two columns. For the bootstrap values we use terms $a^2$ and $a^3$ for $f_\pi$ and $a^2$ and $a^4$ for $F_{S,1}$ (both with $am_0\le0.40$), and $a^2$ only for $g_{4\pi\pi}$ ($am_0\le0.30$). The exact-lattice column of Table~II is obtained from the $N=\infty$ lattice bound-state equation on the Hartree--Fock vacuum at $am_0=0.564$, 0.4, 0.28, 0.2, 0.14, 0.1 and 0.07, keeping only the spacings at which the lattice frequency of the heaviest meson involved satisfies $aM\le 1.2$. Among the forms $c_0+c_2a^2$, $c_0+c_2a^2+c_4a^4$, $c_0+c_2a^2+c_3a^2\ln a$ and $c_0+c_2a^2+c_3a^3$, we take the one whose $c_0$ changes least when the coarsest point is dropped: $c_0+c_2a^2+c_3a^3$ for $f_\pi$ (seven points), and $c_0+c_2a^2+c_3a^2\ln a$ for $F_{S,1}$ (five points, $am_0\le0.28$) and $g_{4\pi\pi}$ (four points, $am_0\le0.2$). The error adds in quadrature the change of $c_0$ when the coarsest point is dropped, its difference from the two-parameter fit $c_0+c_2a^2$, and the convergence error of the lattice values.

\emph{Adjoint QCD$_2$.} The fits have terms $a^2$ and $a^4$, with $a=\sqrt\lambda$ the lattice spacing in units of $1/(g\sqrt N)$, and each bound is weighted by $1/\delta^2$. They use the points with $\lambda\le0.5$: 10 and 9 for the lightest boson at $y=1$ and $y=1/4$, and 5 for the second boson.

\bibliography{references}